%% file: paper.tex
\documentclass[letterpaper]{article} 
\usepackage[preprint]{aaai2027}
\usepackage[hyphens]{url} 
\usepackage{graphicx} 
\usepackage{natbib} 
\usepackage{caption} 
\usepackage{amsmath}
\usepackage{amssymb}
\usepackage{booktabs}
\usepackage{array}
\usepackage{colortbl}
\usepackage{algorithm}
\usepackage{algorithmic}

\newcommand{\method}{CARVE}
\newcommand{\LSE}{\operatorname{LSE}}

\definecolor{tablegray}{gray}{0.92}
\newcommand{\venue}[1]{\textnormal{(#1)}}
\title{CARVE: Coverage-Aware Reduction of Visual Tokens with Attention Correction for Efficient VLM Inference}
\author{
    Pu Chen\textsuperscript{\rm 1},
    Jingkai Ying\textsuperscript{\rm 1},
    Yinhuan Huang\textsuperscript{\rm 1},
    Zhijin Qin\textsuperscript{\rm 1,2}\corresponding
}
\affiliations{
    \textsuperscript{\rm 1}Department of Electronic Engineering, Tsinghua University\\
    \textsuperscript{\rm 2}State Key Laboratory of Space Network and Communications\\
    \{chenp25, yjk23, huangyh24\}@mails.tsinghua.edu.cn, qinzhijin@tsinghua.edu.cn
}

\begin{document}

\maketitle

\begin{abstract}
Vision-language models (VLMs) typically entail substantial inference costs
due to the processing of long sequences of visual tokens. Existing reduction
methods can retain strong performance on general visual understanding
benchmarks. However, they often struggle with referring expression
grounding.
This issue can arise from two factors: insufficient spatial coverage and
altered decoder attention caused by token reduction. To address these issues,
we propose \method{}, a training-free framework that couples
coverage-preserving token reduction with attention correction. \method{}
preserves information from different image regions by selecting spatially
distributed tokens and aggregating discarded features into nearby retained
tokens. It then measures how reduction alters decoder attention and applies a
bounded correction to the retained visual tokens, while remaining compatible
with FlashAttention. Experiments across tasks, VLM architectures, and pruning
ratios show that \method{} improves grounding performance while maintaining
strong performance on general visual understanding benchmarks. Notably, on
Qwen2.5-VL-7B at a 75\% pruning
ratio, \method{} retains 88.53\% of the unpruned model's grounding performance
and 96.90\% of its average performance across nine visual understanding
benchmarks, while
achieving a $1.54\times$ end-to-end speedup with 52.3\% fewer analytic FLOPs.
\end{abstract}

\section{Introduction}
\label{sec:introduction}
Modern vision-language models (VLMs) often encode an image into hundreds or thousands of visual tokens. Processing this long visual prefix increases attention computation during prefill and enlarges the key-value (KV) cache used during decoding, raising inference latency and memory consumption. Training-free visual token reduction is attractive because it mitigates this overhead without updating model parameters. Existing methods reduce this cost by retaining a compact set of visual tokens and, in some cases, aggregating discarded features into them \citep{chen2024fastv,yang2025visionzip,xing2025conical,zhang2025sparsevlm,wen2025dart}. Despite differences in their reduction strategies, these methods often preserve much of the unpruned performance on\pagebreak[4] general visual understanding benchmarks. However, aggregate visual-understanding results do not reveal whether the reduced sequence still provides an effective representation of the specific image region needed for localization.

\begin{figure}[!t]
  \centering
  \includegraphics[width=\columnwidth]{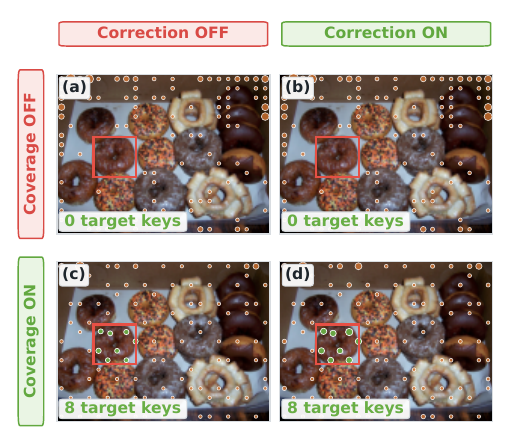}
\caption{Schematic illustration of coverage-preserving reduction and attention
correction. Rows and columns toggle the two components. The red box marks
the queried region. Green and orange circles denote target-region and other
visual keys, respectively; marker sizes illustrate attention changes.}
\label{fig:coverage-correction}
\end{figure}

Referring expression grounding is particularly sensitive when visual token reduction leaves some image regions without an effective representative. The task must associate a linguistic description with a specific image region \citep{kazemzadeh2014referitgame,mao2016refcocog}, so preserving general information about an object is insufficient. With a limited token budget, global importance ranking can retain multiple tokens that carry highly similar visual information. This concentration may leave a small or peripheral region specified by the instruction without an effective representative. N{\"u}wa~\citep{huang2026nuwa} reports that visual grounding degrades more
severely than VQA under aggressive reduction and relates this gap to
disruption of the global spatial reference frame. This observation further highlights the vulnerability of grounding to spatial disruption. However, spatial coverage alone is insufficient. Even when every region
retains a representative, removing other visual keys changes the set over
which softmax attention is normalized, altering the relative
weight assigned to each retained key.

This raises two related questions: whether attention correction can compensate
for missing regional coverage, and whether coverage preservation alone can
control how strongly the decoder attends to the retained target-region keys.
Figure~\ref{fig:coverage-correction} examines these questions through a
controlled $2\times2$ comparison in which the two mechanisms are independently
enabled or disabled.
Without either mechanism, panel~(a) shows that reduction may leave the queried
region without a retained visual key. Enabling correction alone, as in
panel~(b), cannot recover a regional representative that is already missing.
Coverage-preserving reduction retains target-region representatives in
panel~(c), but it does not prevent attention from shifting away from them. Panel~(d) therefore combines the two mechanisms: coverage preservation retains
target-region representatives, while the correction rebalances
their attention relative to competing keys. As a result, the queried region
remains represented and receives stronger attention than with coverage alone.

Motivated by this complementarity, we propose CARVE, a training-free framework
that jointly preserves regional coverage and rebalances attention after
visual token reduction.
CARVE partitions visual tokens into nonempty spatial cells, selects one
text-relevant representative from each cell, and aggregates discarded
features into nearby representatives. It then compares the full and reduced
states to estimate a bounded, prior-weighted per-key attention correction for
the retained visual keys. The correction is implemented through auxiliary
coordinate augmentation, preserving compatibility with
FlashAttention-2~\citep{dao2024flashattention2}.

We evaluate \method{} on three VLM backbones:
Qwen2.5-VL-7B~\citep{bai2025qwen25vl},
LLaVA-NeXT-7B~\citep{liu2024llava16}, and
InternVL2.5-8B~\citep{chen2024internvl25}.
On Qwen2.5-VL-7B at a 75\% pruning ratio, \method{} retains
88.53\% of the unpruned model's grounding performance and achieves an
average retention of 96.90\% across nine visual understanding benchmarks with
a $1.54\times$ end-to-end speedup with 52.3\% fewer analytic FLOPs.
At the same pruning ratio on InternVL2.5-8B, \method{} retains 89.48\% of
the unpruned model's grounding performance and achieves an average
retention of 98.20\% across six visual understanding benchmarks, including
VQA and captioning tasks. At the
most aggressive evaluated setting on LLaVA-NeXT-7B (94.4\% pruning),
it achieves an average retention of 95.35\% across nine visual understanding
benchmarks.

Our contributions are threefold:
\begin{itemize}
    \item We analyze the fragility of referring expression grounding under
    visual token reduction from two complementary perspectives:
    insufficient spatial coverage and changes in decoder attention caused
    by reduction.

    \item We propose \method{}, a training-free framework that combines
    spatially distributed selection, aggregation of discarded features,
    and bounded attention correction, while keeping the main prefill
    computation compatible with FlashAttention-2.

    \item We evaluate \method{} across three VLM backbones and multiple
    pruning ratios. The results show improved grounding retention and strong
    performance on general visual understanding tasks.
\end{itemize}

\newlength{\carveOriginalDblTextFloatSep}
\setlength{\carveOriginalDblTextFloatSep}{\dbltextfloatsep}
\setlength{\dbltextfloatsep}{23pt plus 2pt minus 4pt}

\begin{figure*}[!t]
  \centering
  \includegraphics[width=\textwidth]{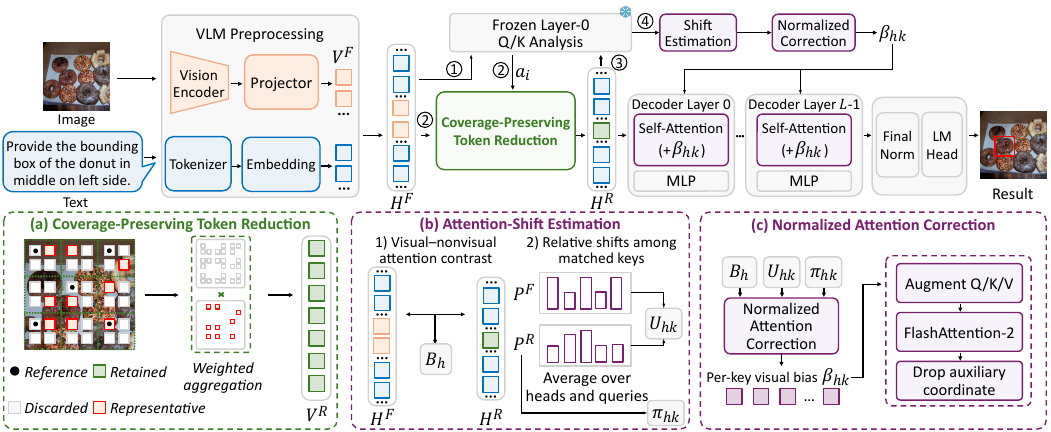}
  \caption{Overview of \method{}.
  \method{} reduces the full multimodal state $H^F$ to $H^R$ before decoder
  execution and reuses a normalized per-key bias across all decoder layers.
  \textit{(a)} It selects one representative per spatial cell and aggregates all original visual features into their two nearest retained
representatives.
  \textit{(b)} Comparing $H^F$ and $H^R$ yields the visual--nonvisual contrast
  decrease $B_h$, reduced-state prior $\pi_{hk}$, and relative shift $U_{hk}$
  among matched keys.
  \textit{(c)} The estimated $B_h$, $U_{hk}$, and $\pi_{hk}$ are normalized to
obtain the per-key visual bias $\beta_{hk}$, which is efficiently implemented
through auxiliary-coordinate augmentation.}
  \label{fig:carve-overview}
\end{figure*}

\section{Related Work}
\label{sec:related-work}

\subsection{Vision-Language Models}

Vision-language models commonly combine a vision encoder with a large language
model by mapping visual features into the language model's embedding space.
LLaVA~\citep{NEURIPS2023_6dcf277e} uses a linear projector together with visual
instruction tuning, whereas BLIP-2~\citep{pmlr-v202-li23q} introduces a
Querying Transformer to connect a frozen image encoder and a frozen language
model. Recent models process images at higher or variable resolutions
to preserve fine-grained visual details. LLaVA-NeXT~\citep{liu2024llava16}
increases input resolution and supports flexible aspect ratios,
Qwen2.5-VL~\citep{bai2025qwen25vl} converts images of different sizes into
visual sequences of corresponding lengths, and
InternVL2.5~\citep{chen2024internvl25} uses dynamic image tiling for
high-resolution inputs. These designs can produce long visual sequences,
increasing attention computation and the size of the KV cache during
inference. This computational burden motivates visual token reduction for
efficient VLM inference.

\subsection{Visual Token Reduction for VLMs}

Training-free visual token reduction shortens visual sequences without
updating the underlying VLM. Existing methods mainly differ in how they select
tokens, whether they aggregate discarded information, and where reduction is
applied. FastV~\citep{chen2024fastv} and
SparseVLM~\citep{zhang2025sparsevlm} use attention to identify tokens for
removal, while DART~\citep{wen2025dart} focuses on feature duplication.
ApET~\citep{ma2026apet} uses reconstruction error, and
ZOO-Prune~\citep{kim2026zooprune} combines sensitivity and diversity.
VisionZip~\citep{yang2025visionzip} retains dominant visual tokens and merges
the remaining tokens according to semantic similarity, while
SpecFlow~\citep{li2026specflow} combines graph based importance propagation
with spatial allocation. PyramidDrop~\citep{xing2025conical}
progressively reduces tokens across decoder stages, whereas
VScan~\citep{zhang2026vscan} performs reduction in both the vision encoder and
decoder. N{\"u}wa~\citep{huang2026nuwa} further addresses spatial integrity
under visual token reduction. CARVE preserves spatial coverage during token
reduction and additionally estimates a bounded attention correction by
comparing the full and reduced decoder states.

\section{Method}
\label{sec:method}
We present \method{}, a training-free framework for efficient VLM inference.
As illustrated in Figure~\ref{fig:carve-overview}, \method{} follows two
complementary principles: preserving spatial coverage during visual token
reduction and correcting the resulting changes in decoder attention.
\subsection{Preliminaries}
\label{sec:method-overview}

\paragraph{Multimodal prefill.}
Given an image $I$ and a textual instruction $\mathcal X$, the vision encoder
and projector produce an ordered sequence of visual tokens
$V=[\mathbf v_1,\ldots,\mathbf v_N]^{\mathsf T}\in\mathbb R^{N\times D}$.
The tokenizer and embedding layer produce a sequence of nonvisual tokens
$T\in\mathbb R^{M\times D}$. Following the backbone's native input order, the
decoder receives
$H=[T^{\mathrm{pre}};V;T^{\mathrm{post}}]\in\mathbb R^{S\times D}$,
where $T^{\mathrm{pre}}$ and $T^{\mathrm{post}}$ are the nonvisual tokens
before and after the visual block, $S=N+M$, and $D$ is the decoder embedding
dimension. During prefill, the decoder applies causal self-attention to $H$
and initializes the per-layer key--value (KV) cache used for autoregressive
decoding.

\paragraph{Self-attention and reduction cost.}
For a fixed decoder layer and attention head with dimension $d$, let
$\mathbf q_m,\mathbf k_j\in\mathbb R^d$ denote the query at text position
$m$ and the key at a causally visible position $j\in\mathcal P_m$,
respectively, after the backbone's native positional transformation.
Suppressing the layer and head indices, their attention logit is
$\ell_{mj}=\mathbf q_m^{\mathsf T}\mathbf k_j/\sqrt d$.
Causal self-attention over the full multimodal sequence requires
$O(S^2d)$ operations per head during prefill. If visual token reduction
retains $N_R<N$ visual tokens, the subsequent decoder layers process
$S_R=M+N_R<S$ positions, reducing the corresponding attention cost to
$O(S_R^2d)$. We later apply this logit definition to the full and reduced sequences to
measure the resulting changes in decoder attention.

\subsection{Coverage-Preserving Token Reduction}
\label{sec:method-selector}

\paragraph{Spatial partitioning and representative selection.}
Let $V^F=[\mathbf v_1^F,\ldots,\mathbf v_N^F]^{\mathsf T}$ denote the full
visual token states before reduction, and let $\mathbf p_i$ be the native
position of token $i$. To partition the visual grid, \method{} constructs
$N_R$ spatially distributed reference points. Each point is matched to a
distinct original visual token, which serves as a matched reference token
indexed by $i_c^0$. Every visual token $i$ is then assigned to the matched
reference token $i_c^0$ whose native position $\mathbf p_{i_c^0}$ is closest
to $\mathbf p_i$, forming a cell $\mathcal C_c$. This procedure produces exactly $N_R$
nonempty cells. The
reference layout and exact assignment are specified in Appendix~\ref{app:implementation}. To condition the choice on the instruction, let $\mathcal Q$ denote the post-visual text-token positions used as attention
queries, and let $\mathcal H$
contain all query heads. We average their attention in the first decoder
layer:
\begin{equation}
  a_i=
  \frac{1}{|\mathcal H||\mathcal Q|}
  \sum_{h\in\mathcal H}\sum_{m\in\mathcal Q}
  \frac{\mathrm{e}^{\ell_{mi}^{(h)}}}
       {\sum_{j\in\mathcal P_m}\mathrm{e}^{\ell_{mj}^{(h)}}},
  \label{eq:visual-relevance}
\end{equation}
where $\mathcal P_m$ is the causal key set visible to position $m$. After
local smoothing and normalization within each cell, these scores yield
$u_i\in[0,1]$. For $i\in\mathcal C_c$, let
$\widehat{\mathbf v}_i=\mathbf v_i^F/\|\mathbf v_i^F\|_2$ and define its
local representativeness as
$r_i=|\mathcal C_c|^{-1}\sum_{j\in\mathcal C_c}
\widehat{\mathbf v}_i^{\mathsf T}\widehat{\mathbf v}_j$.
We define $\delta_i\in[0,1]$ as the distance from token $i$ to its matched
reference token, normalized by the distance to the nearest reference token
in another cell and clipped to $[0,1]$. We
further define
$\Delta_c=\max_{i\in\mathcal C_c}r_i-\min_{i\in\mathcal C_c}r_i$.
The global reliability $\kappa\in[0,1]$ increases when the visual relevance
and the magnitudes of the text states are concentrated. It controls how
strongly selection may depart from the matched reference token. The cell
reliability $\zeta_c\in[0,1]$ combines global relevance concentration with
the relevance contrast within cell $\mathcal C_c$ and controls the
contribution of $u_i$. Their exact definitions are given in Appendix~\ref{app:implementation}. We score each candidate by
\begin{equation}
  s_i
  =\kappa^2\bigl(r_i-r_{i_c^0}\bigr)
  -\Delta_c\delta_i^2
  +\Delta_c\kappa^2\zeta_c u_i,
\end{equation}
and retain the highest-scoring token in each cell. Thus, the retained set
balances local representativeness, proximity to the matched reference token,
and relevance to the instruction.

\paragraph{Discarded feature aggregation.}
To preserve local content that would otherwise be discarded, we aggregate
the full set of original visual tokens into the retained representatives.
The source index $i\in\{1,\ldots,N\}$ includes both retained and discarded
tokens. Let $\omega_{ik}$ denote the assignment weight from source token
$i$ to retained representative $k$. Each source token is assigned to its two nearest retained representatives
with weights that sum to one.
Their values combine the token's projected spatial position with its feature
similarity to the two representatives. The diversity of the text states controls how much of each source feature is
assigned to the second representative. Let $q_i>0$ denote the contribution
weight of source token $i$, computed from its normalized feature norm,
text-state diversity, and spatial coherence. We use
$\alpha_{\mathrm{anc}}>1$ to reinforce the original feature of each retained
representative. For retained token $k$, we
compute
\begin{equation}
  \begin{aligned}
    \widetilde{\mathbf v}_k
    &=
    \frac{\sum_{i=1}^{N} q_i\omega_{ik}\mathbf v_i^F
    +(\alpha_{\mathrm{anc}}-1)\mathbf v_k^F}
    {\sum_{i=1}^{N} q_i\omega_{ik}+(\alpha_{\mathrm{anc}}-1)},\\
    \mathbf v_k^R
    &=
    \widetilde{\mathbf v}_k+
    \bigl[(\mathbf v_k^F-\widetilde{\mathbf v}_k)^{\mathsf T}
    \widehat{\mathbf v}_k\bigr]\widehat{\mathbf v}_k ,
  \end{aligned}
  \label{eq:feature-aggregation}
\end{equation}
The second line restores the projection along the original representative
direction. Exact assignment and source-weight definitions, together with the
setting of $\alpha_{\mathrm{anc}}$, are provided in Appendix~\ref{app:implementation}. The retained tokens keep their original positions, producing
$V^R\in\mathbb R^{N_R\times D}$.

\begin{table*}[!t]
  \centering
  \footnotesize
  \setlength{\tabcolsep}{2pt}
  \begin{tabular*}{0.99\textwidth}{@{\extracolsep{\fill}}lcccccccccc@{}}
    \toprule
    Method & GQA & MMB & MMB$^{\mathrm{CN}}$ & MME & POPE
      & SQA & VQA$^{\mathrm{V2}}$
      & VQA$^{\mathrm{Text}}$ & VizWiz & Avg. (\%) \\
    \midrule
    \rowcolor{tablegray}
    \multicolumn{11}{c}{\textit{Upper Bound, 2880 Tokens (100\%)}} \\
    LLaVA-NeXT-7B & 64.26 & 68.05 & 60.55 & 1849.30 & 86.44
      & 70.25 & 81.82 & 61.40 & 57.10 & 100.00 \\
    \midrule
    \rowcolor{tablegray}
    \multicolumn{11}{c}{\textit{Retain 640 Tokens ($\downarrow 77.8\%$)}} \\
    DART \venue{EMNLP25} & 63.21 & 66.92 & 59.14 & 1798.64
      & 85.90 & 69.11 & 80.68 & 60.69 & \textbf{55.90} & 98.30 \\
    N{\"u}wa \venue{ICLR26} & 63.38 & 66.30 & 58.17
      & \textbf{1882.69} & 86.03 & 68.52 & \textbf{80.76}
      & 59.58 & 55.55 & 98.22 \\
    ApET \venue{CVPR26} & \textbf{63.82} & 66.14 & 59.76 & 1822.38
      & 87.01 & 68.67 & 79.67 & 56.36 & 55.12 & 97.54 \\
    ZOO-Prune \venue{CVPR26} & 62.24 & 65.74 & 58.54 & 1806.01
      & 86.82 & 67.53 & 79.45 & 58.28 & 55.42 & 97.05 \\
    VScan \venue{TMLR26} & 63.23 & 67.17 & \textbf{60.41} & 1811.67
      & 86.77 & 67.77 & 79.60 & 59.63 & 55.81 & 98.20 \\
    SpecFlow \venue{ICML26} & 61.46 & 66.23 & 59.18 & 1798.74
      & 85.16 & 68.27 & 79.12 & 58.48 & 54.97 & 96.88 \\
    \textbf{\method{} (ours)} & 62.60 & \textbf{68.21} & 59.30
      & 1824.99 & \textbf{87.04} & \textbf{69.51} & 80.48
      & \textbf{60.93} & 54.95
      & \textbf{98.64} \\
    \midrule
    \rowcolor{tablegray}
    \multicolumn{11}{c}{\textit{Retain 320 Tokens ($\downarrow 88.9\%$)}} \\
    DART \venue{EMNLP25} & 61.29 & 65.90 & 57.47 & 1705.85
      & 83.39 & 68.22 & 78.46 & 58.57 & 54.64 & 95.55 \\
    N{\"u}wa \venue{ICLR26} & \textbf{62.28} & 64.89 & 57.61
      & \textbf{1813.11} & 84.30 & 68.07 & 78.91
      & 58.48 & 54.58 & 96.35 \\
    ApET \venue{CVPR26} & 61.57 & 63.92 & 56.78 & 1727.30
      & \textbf{85.62} & 67.92 & 75.82 & 53.95 & 53.24 & 94.05 \\
    ZOO-Prune \venue{CVPR26} & 61.03 & 64.86 & 57.38
      & 1802.50 & 85.52 & 67.58 & 77.87 & 58.07 & 54.97 & 95.96 \\
    VScan \venue{TMLR26} & 61.15 & 65.21 & 58.84 & 1770.68
      & 84.56 & 66.93 & 76.93 & 57.96 & 53.27 & 95.41 \\
    SpecFlow \venue{ICML26} & 59.68 & 65.72 & 58.00 & 1684.73
      & 81.47 & 67.43 & 76.53 & 57.48 & 54.80 & 94.41 \\
    \textbf{\method{} (ours)} & 61.38 & \textbf{67.59} & \textbf{60.38}
      & 1763.52 & 85.60 & \textbf{68.77} & \textbf{79.44}
      & \textbf{60.35}
      & \textbf{55.88} & \textbf{97.79} \\
    \midrule
    \rowcolor{tablegray}
    \multicolumn{11}{c}{\textit{Retain 160 Tokens ($\downarrow 94.4\%$)}} \\
    DART \venue{EMNLP25} & 57.32 & 61.56 & 53.41 & 1684.28
      & 77.22 & 68.52 & 73.62 & 55.21 & 52.91 & 90.93 \\
    N{\"u}wa \venue{ICLR26} & \textbf{59.98} & 61.98 & 53.82
      & 1688.89 & 79.92 & 67.33 & 75.97 & 56.33 & 53.38 & 92.33 \\
    ApET \venue{CVPR26} & 58.40 & 59.67 & 51.84 & 1665.92
      & 81.55 & 67.43 & 71.97 & 51.41 & 51.09 & 89.53 \\
    ZOO-Prune \venue{CVPR26} & 59.66 & 63.85 & 56.46
      & 1721.79 & \textbf{82.78} & 67.53 & 75.88 & 55.69 & 55.12 & 93.88 \\
    VScan \venue{TMLR26} & 57.66 & 61.86 & 52.58 & 1640.60
      & 79.86 & \textbf{68.96} & 72.59 & 55.01 & 49.74 & 90.24 \\
    SpecFlow \venue{ICML26} & 57.17 & 63.94 & 54.49 & 1595.74
      & 76.04 & 67.63 & 73.29 & 55.64 & \textbf{55.30} & 91.17 \\
    \textbf{\method{} (ours)} & 59.59 & \textbf{66.87} & \textbf{57.52}
      & \textbf{1738.55}
      & 82.44 & 68.52 & \textbf{76.96} & \textbf{58.26} & 54.99
      & \textbf{95.35} \\
    \bottomrule
  \end{tabular*}
  \caption{Performance comparison on LLaVA-NeXT-7B across nine benchmarks
  at three visual token budgets.}
  \label{tab:llava-next-main}
\end{table*}

\subsection{Reduction-Induced Attention-Shift Estimation}
\label{sec:method-attention-shift}

\paragraph{Attention contrast between visual and nonvisual keys.}
Reduction decreases the number of visual keys and modifies the retained
visual representations through feature aggregation. To measure how these changes affect decoder attention, we form the full state
$H^F=[T^{\mathrm{pre}};V^F;T^{\mathrm{post}}]$ and the reduced state
$H^R=[T^{\mathrm{pre}};V^R;T^{\mathrm{post}}]$. Before decoder execution, we obtain their attention logits using the input
normalization, Q/K projections, and native positional transformation of the
same frozen first decoder layer. Let $\ell^\tau_{hgmj}$ denote the attention logit from text query $m$ to key
$j$, where $\tau=F$ refers to the full state $H^F$ and $\tau=R$ refers to
the reduced state $H^R$. Here, $h$ indexes a KV head, while
$g\in\{1,\ldots,G\}$ indexes one of the $G$ query heads that share it.
Standard multi-head attention corresponds to $G=1$. Let $M_q=|\mathcal Q|$ denote the number of text query positions. Let $\mathcal I_V^\tau$ and $\mathcal I_{\neg V}^\tau$ denote the visual
and nonvisual key sets, respectively. For each query,
$C_{hgm}^{\tau}$ measures the aggregate preference for visual keys over
nonvisual keys. We then summarize its decrease after reduction by
$B_h$:
\begin{equation}
  \begin{aligned}
    C_{hgm}^{\tau}
    &=
    \LSE_{j\in\mathcal I_V^{\tau}}\ell_{hgmj}^{\tau}
    -\LSE_{j\in\mathcal I_{\neg V}^{\tau}}\ell_{hgmj}^{\tau},\\
    B_h
    &=\frac{1}{GM_q}
      \sum_{g=1}^{G}\sum_{m\in\mathcal Q}
      \phi\!\left(C_{hgm}^{F}-C_{hgm}^{R}\right).
  \end{aligned}
  \label{eq:modality-partition}
\end{equation}
Here $\LSE$ denotes log-sum-exp,
$\phi(x)=\max\{0,\log 2-\operatorname{softplus}(-x)\}$, and
$\operatorname{softplus}(x)=\log(1+\exp x)$. The bounded quantity $B_h\in[0,\log 2]$ summarizes decreases in the
visual--nonvisual log-partition contrast. It is zero when reduction does not
decrease this contrast.

\paragraph{Attention shifts among matched visual keys.}
The scalar $B_h$ captures the overall decrease in visual--nonvisual
contrast but does not show how attention is redistributed among the retained
visual keys. Because discarded keys have no counterpart in the reduced
state, we restrict this comparison to the retained keys represented in both
states. For each retained key $k\in\mathcal I_V^R$, let
$\mu(k)\in\mathcal I_V^F$ denote its corresponding key position in the full
state. To index the same retained key in both states, we define
$\mu_F(k)=\mu(k)$ and $\mu_R(k)=k$. For each state, we normalize the attention logits only over this matched set
of retained visual keys:
\begin{equation}
  P^\tau_{hgmk}
  =
  \frac{\mathrm e^{\ell^\tau_{hgm,\mu_\tau(k)}}}
       {\sum_{k'\in\mathcal I_V^R}
        \mathrm e^{\ell^\tau_{hgm,\mu_\tau(k')}}},
  \quad \tau\in\{F,R\}.
  \label{eq:matched-key-probabilities}
\end{equation}
Thus, $P^\tau_{hgmk}$ is the attention share of key $k$ among the retained
visual keys represented in both states, rather than its probability over all
keys. Averaging $P^R$ over the $G$ query heads associated with KV head $h$ and
the $M_q$ text positions gives the reduced-state prior
$\pi_{hk}=(GM_q)^{-1}\sum_{g=1}^{G}\sum_{m\in\mathcal Q}P^R_{hgmk}$.
Because each $P^R$ is normalized over the matched key set, the prior satisfies
$\sum_{k\in\mathcal I_V^R}\pi_{hk}=1$. The relative shift is
\begin{equation}
  U_{hk}
  =\tanh\!\left(
    \frac{1}{GM_q}\sum_{g=1}^{G}\sum_{m\in\mathcal Q}
    \log\frac{P^F_{hgmk}}{P^R_{hgmk}}
  \right).
  \label{eq:attention-shift}
\end{equation}
Here $U_{hk}\in(-1,1)$ measures the change in key $k$'s attention share
within the matched visual key set. A positive value indicates a smaller
share after reduction, while a negative value indicates a larger share.
The overall contrast between visual and nonvisual keys is captured separately
by $B_h$.

\subsection{Normalized Attention Correction and Efficient Implementation}
\label{sec:method-bias}

\paragraph{Normalized attention correction.}
For each KV head, the contrast decrease $B_h$ determines the overall
correction scale, while $U_{hk}$ guides how the correction varies across
retained visual keys. Since $B_h\in[0,\log 2]$, we set
$\rho_h=B_h/\log 2\in[0,1]$ to scale the influence of $U_{hk}$ according
to the overall contrast decrease. When $B_h=0$, the resulting correction
vanishes. We then define the normalized bias
\begin{equation}
  \beta_{hk}
  =
  B_h+\rho_hU_{hk}
  -\log\sum_{k'\in\mathcal I_V^R}
    \pi_{hk'}\mathrm e^{\rho_hU_{hk'}}.
  \label{eq:correction-bias}
\end{equation}
This closed-form normalization enforces
\begin{equation}
  \sum_{k\in\mathcal I_V^R}\pi_{hk}\mathrm e^{\beta_{hk}}
  =\mathrm e^{B_h}.
  \label{eq:normalization-constraint}
\end{equation}
Thus, the normalization fixes the prior-weighted sum of
$\mathrm e^{\beta_{hk}}$ to $\mathrm e^{B_h}$, while $U_{hk}$ controls its
relative variation across the retained visual keys. Accordingly,
$\beta_{hk}$ is a prior-weighted, query-independent normalization estimate
derived from aggregate full- and reduced-state statistics, rather than an
exact reconstruction of the original query-wise attention distribution.

\paragraph{Efficient implementation.}
\label{sec:method-flash}

The bias is estimated once from the frozen first-layer projections and reused
across all decoder layers. Because $\beta_{hk}$ is constant across queries,
we apply it without constructing a dense bias tensor indexed by queries and
keys. We realize this bias through matrix augmentation. Let
$\mathbf y_j\in\mathbb R^d$ denote the value vector at key position $j$.
For head dimension $d$, we use
$\widehat{\mathbf q}=[\mathbf q;1]$,
$\widehat{\mathbf k}_j=[\mathbf k_j;\sqrt d\,\beta_{hj}]$, and
$\widehat{\mathbf y}_j=[\mathbf y_j;0]$, which gives
\begin{equation}
  \frac{\widehat{\mathbf q}^{\mathsf T}\widehat{\mathbf k}_j}{\sqrt d}
  =
  \frac{\mathbf q^{\mathsf T}\mathbf k_j}{\sqrt d}+\beta_{hj}.
  \label{eq:augmented-logit}
\end{equation}
Here $\beta_{hj}=\beta_{hk}$ for retained visual key $k$ and is zero for
nonvisual keys.
During prefill, FlashAttention-2~\citep{dao2024flashattention2} evaluates the
augmented tensors. After attention, we remove the auxiliary output coordinate. The KV cache
stores only keys and values with the backbone's native head dimension. The implementation for autoregressive decoding is provided in Appendix~\ref{app:correction}.

\section{Experiments}
\label{sec:experiments}

\begin{table*}[!t]
  \centering
  \footnotesize
  \setlength{\tabcolsep}{0.3mm}
  \begin{tabular*}{0.99\textwidth}{@{\extracolsep{\fill}}lcccccccccc@{\hspace{1mm}}ccccccc@{}}
    \toprule
    \multicolumn{11}{c}{\textbf{Qwen2.5-VL-7B}}
      & \multicolumn{7}{c}{\textbf{InternVL2.5-8B}} \\
    \cmidrule(lr){1-11}\cmidrule(lr){12-18}
    Method & GQA & MMB & MMB$^{\mathrm{CN}}$ & MME & POPE
      & SQA & VQA$^{\mathrm{V2}}$
      & VQA$^{\mathrm{Text}}$ & VizWiz & Avg. (\%)
      & MME & POPE & \shortstack{No\\Caps} & \shortstack{OK-\\VQA}
      & \shortstack{Viz\\Wiz} & VQA$^{\mathrm{V2}}$ & Avg. (\%) \\
    \midrule
    \rowcolor{tablegray}
    \multicolumn{11}{c}{\textit{Upper Bound, Full Visual Tokens (100\%)}}
      & \multicolumn{7}{c}{\textit{Upper Bound, Full Visual Tokens (100\%)}} \\
    Vanilla & 60.9 & 83.1 & 81.6 & 2309 & 86.3 & 88.4 & 84.0
      & 77.6 & 69.5 & 100.00
      & 2351 & 90.6 & 1.16 & 64.4 & 63.8 & 83.0 & 100.00 \\
    \midrule
    \rowcolor{tablegray}
    \multicolumn{11}{c}{\textit{Retain 25\% Visual Tokens ($\downarrow 75\%$)}}
      & \multicolumn{7}{c}{\textit{Retain 25\% Visual Tokens ($\downarrow 75\%$)}} \\
    DART & 57.7 & 79.1 & 76.5 & 2189 & 82.6 & 74.1 & 79.1
      & 69.3 & 66.8 & 93.06
      & 2166 & 88.5 & 1.06 & 63.3 & 61.6 & 78.5 & 95.15 \\
    N{\"u}wa & 58.3 & 79.5 & 77.4 & 2306 & 85.8 & 83.5 & 79.7
      & 73.8 & 66.3 & 96.14
      & 2129 & 86.9 & \textbf{1.13} & 64.0 & 61.8 & 78.5 & 95.75 \\
    ApET & 59.4 & 78.2 & 76.3 & 2234 & 85.5 & 75.5 & 80.8
      & 67.2 & 66.6 & 93.87
      & 2009 & 90.4 & 1.09 & 61.8 & 59.4 & 78.8 & 93.85 \\
    ZOO-Prune & \textbf{59.8} & 78.5 & 76.3 & 2117 & 85.4 & 85.2 & 80.7
      & 64.5 & 64.5 & 93.91
      & 2066 & 89.9 & 1.11 & 62.2 & 59.5 & 78.6 & 94.54 \\
    VScan & 59.6 & 78.5 & 75.9 & 2250 & \textbf{86.6} & 74.9
      & \textbf{81.8} & \textbf{75.5} & \textbf{68.1} & 95.59
      & 2234 & 90.2 & \textbf{1.13} & \textbf{64.1} & 62.2
      & 81.1 & 97.80 \\
    SpecFlow & 54.7 & 76.4 & 73.4 & 2017 & 77.1 & 83.4 & 75.6
      & 63.5 & 66.7 & 90.05
      & 1915 & 80.9 & 1.10 & 60.7 & 58.1 & 71.4 & 89.45 \\
    \textbf{\method{}} & 59.1 & \textbf{81.3} & \textbf{79.2}
      & \textbf{2309} & 84.5 & \textbf{87.5} & 80.1
      & 74.4 & 64.1 & \textbf{96.90}
      & \textbf{2327} & \textbf{90.7} & 1.09 & 64.0 & \textbf{62.4}
      & \textbf{82.3} & \textbf{98.20} \\
    \midrule
    \rowcolor{tablegray}
    \multicolumn{11}{c}{\textit{Retain 10\% Visual Tokens ($\downarrow 90\%$)}}
      & \multicolumn{7}{c}{\textit{Retain 10\% Visual Tokens ($\downarrow 90\%$)}} \\
    DART & 51.4 & 73.3 & 70.9 & 2013 & 73.8 & 72.5 & 71.1
      & 59.4 & 62.5 & 85.04
      & 1649 & 68.4 & 0.64 & 51.6 & 55.9 & 60.4 & 73.56 \\
    N{\"u}wa & 53.7 & 74.6 & \textbf{74.5} & \textbf{2130}
      & 80.6 & 83.4 & 75.4 & 65.3 & 63.6 & 90.51
      & 1996 & 83.8 & \textbf{1.08} & 62.1 & 57.8 & 73.5 & 90.94 \\
    ApET & 56.2 & 72.6 & 70.1 & 1948 & 82.4 & 73.6 & 75.7
      & 57.7 & 62.2 & 86.95
      & 1805 & 88.6 & 0.91 & 58.3 & 56.7 & 72.5 & 86.60 \\
    ZOO-Prune & 56.3 & 73.7 & 71.4 & 1949 & 82.1 & 81.5
      & 75.6 & 53.8 & 59.8 & 87.30
      & 1847 & 87.9 & 0.97 & 59.0 & 57.4 & 73.4 & 88.18 \\
    VScan & 57.2 & 75.4 & 72.7
      & 2016 & \textbf{83.6} & 73.7 & \textbf{79.9}
      & \textbf{69.0} & \textbf{66.4} & 91.21
      & 2087 & \textbf{89.0} & 1.02 & 62.1 & 59.2 & 75.8 & 92.56 \\
    SpecFlow & 50.9 & 71.3 & 69.5 & 1813 & 70.6 & 78.4 & 69.2
      & 52.9 & 62.5 & 82.64
      & 1744 & 76.2 & 0.96 & 56.8 & 55.5 & 64.9 & 82.41 \\
    \textbf{\method{}} & \textbf{57.7} & \textbf{76.8} & 73.3
      & 2103 & 82.7 & \textbf{83.6} & 76.4
      & 65.5 & 63.0 & \textbf{91.61}
      & \textbf{2144} & 88.4 & 1.06 & \textbf{62.4}
      & \textbf{62.2} & \textbf{78.4} & \textbf{94.82} \\
    \bottomrule
  \end{tabular*}
  \caption{Performance comparison on Qwen2.5-VL-7B and InternVL2.5-8B
  across visual understanding benchmarks at two visual token budgets.}
  \label{tab:vqa-main}
  \label{tab:internvl-main}
\end{table*}

\subsection{Experimental Setting}
\label{sec:exp-setup}

\noindent\textbf{Models and Baselines.}
We evaluate \method{} on Qwen2.5-VL-7B~\citep{bai2025qwen25vl},
LLaVA-NeXT-7B~\citep{liu2024llava16}, and
InternVL2.5-8B~\citep{chen2024internvl25}. All pretrained parameters remain frozen.  We
compare \method{} with six recent visual token reduction baselines:
DART~\citep{wen2025dart}, N{\"u}wa~\citep{huang2026nuwa},
ApET~\citep{ma2026apet},
ZOO-Prune~\citep{kim2026zooprune}, VScan~\citep{zhang2026vscan}, and
SpecFlow~\citep{li2026specflow}.

\noindent\textbf{Benchmarks.}
We evaluate \method{} on 14 benchmarks.  Referring expression grounding is
evaluated on RefCOCO~\citep{kazemzadeh2014referitgame},
RefCOCO+~\citep{kazemzadeh2014referitgame}, and
RefCOCOg~\citep{mao2016refcocog}.  Visual question answering is evaluated on
GQA~\citep{hudson2019gqa}, VQAv2~\citep{goyal2017vqav2}, TextVQA~\citep{singh2019textvqa}, and VizWiz~\citep{gurari2018vizwiz}.  We further include MMBench~\citep{liu2023mmbench},
MMBench-CN~\citep{liu2023mmbench}, and MME~\citep{fu2023mme}
for multimodal evaluation, POPE~\citep{li2023pope}
for object hallucination, ScienceQA~\citep{lu2022scienceqa}
for science reasoning, and OK-VQA~\citep{marino2019okvqa}
for knowledge-based visual question answering.
We also evaluate image captioning on NoCaps~\citep{agrawal2019nocaps}.

\noindent\textbf{Implementation Details.}
We follow the default inference settings specified in the official
implementation of each VLM.  For each backbone, \textbf{Avg.} is computed by
normalizing the underlying unrounded score for each included benchmark by its corresponding unpruned score and then averaging the resulting
ratios.  Detailed scoring protocols, implementation details, and
hyperparameter settings are provided in Appendix~\ref{app:evaluation}.

\begin{table*}[!t]
  \centering
  \footnotesize
  \renewcommand{\arraystretch}{1.05}
  \setlength{\tabcolsep}{0.4mm}
  \begin{tabular*}{0.99\textwidth}{@{\extracolsep{\fill}}l*{9}{c}@{\hspace{1mm}}*{9}{c}@{}}
    \toprule
    & \multicolumn{9}{c}{\textbf{Qwen2.5-VL-7B}}
      & \multicolumn{9}{c}{\textbf{InternVL2.5-8B}} \\
    \cmidrule(lr){2-10}\cmidrule(lr){11-19}
    & \multicolumn{3}{c}{RefCOCO} & \multicolumn{3}{c}{RefCOCO+}
      & \multicolumn{2}{c}{RefCOCOg} &
      & \multicolumn{3}{c}{RefCOCO} & \multicolumn{3}{c}{RefCOCO+}
      & \multicolumn{2}{c}{RefCOCOg} & \\
    \cmidrule(lr){2-4}\cmidrule(lr){5-7}\cmidrule(lr){8-9}
    \cmidrule(lr){11-13}\cmidrule(lr){14-16}\cmidrule(lr){17-18}
    Method & val & testA & testB & val & testA & testB & val & test
      & Avg. (\%) & val & testA & testB & val & testA & testB & val
      & test & Avg. (\%) \\
    \midrule
    \rowcolor{tablegray}
    \multicolumn{10}{c}{\textit{Upper Bound, Full Visual Tokens (100\%)}}
      & \multicolumn{9}{c}{\textit{Upper Bound, Full Visual Tokens (100\%)}} \\
    Vanilla & 89.32 & 92.59 & 85.06 & 83.46 & 88.75
      & 76.11 & 86.70 & 87.05 & 100.00
      & 90.22 & 94.59 & 86.12 & 85.08 & 91.58 & 78.77
      & 87.09 & 87.61 & 100.00 \\
    \midrule
    \rowcolor{tablegray}
    \multicolumn{10}{c}{\textit{Retain 25\% Visual Tokens ($\downarrow 75\%$)}}
      & \multicolumn{9}{c}{\textit{Retain 25\% Visual Tokens ($\downarrow 75\%$)}} \\
    DART & 41.90 & 43.87 & 36.47 & 37.70 & 40.05
      & 31.89 & 39.11 & 38.25 & 44.80
      & 38.93 & 43.63 & 34.60 & 34.93 & 40.73 & 31.99
      & 40.05 & 40.06 & 43.41 \\
    N{\"u}wa & 77.10 & 81.14 & 73.58 & 68.15 & 73.96
      & 62.45 & \textbf{74.88} & 74.10 & 84.87
      & 69.23 & 77.07 & 60.37 & 63.00 & 71.39 & 53.43
      & 64.83 & 64.22 & 74.49 \\
    ApET & 58.20 & 64.91 & 52.29 & 53.48 & 61.00
      & 44.79 & 53.12 & 53.28 & 63.86
      & 39.24 & 43.19 & 36.98 & 36.36 & 39.28 & 33.05
      & 38.17 & 38.86 & 43.48 \\
    ZOO-Prune & 73.90 & 79.97 & 66.24 & 67.72
      & 74.80 & 57.03 & 68.10 & 68.86 & 80.62
      & 50.42 & 56.35 & 44.18 & 45.00 & 52.29 & 39.64
      & 48.24 & 48.99 & 54.80 \\
    VScan & 73.68 & 79.67 & 68.62 & 66.56
      & 74.50 & 59.19 & 68.93 & 69.49 & 81.25
      & 53.24 & 57.56 & 49.91 & 48.87 & 53.60 & 44.57
      & 51.37 & 52.06 & 58.60 \\
    SpecFlow & 56.88 & 63.05 & 49.26 & 49.97
      & 56.46 & 42.18 & 50.98 & 50.69 & 60.70
      & 30.74 & 34.91 & 26.67 & 26.10 & 30.48 & 21.95
      & 26.35 & 27.14 & 31.88 \\
    \textbf{\method{}} & \textbf{81.65} & \textbf{84.85}
      & \textbf{75.41} & \textbf{74.29} & \textbf{79.51}
      & \textbf{65.74} & 74.49 & \textbf{74.54}
      & \textbf{88.53} & \textbf{81.47} & \textbf{87.31}
      & \textbf{76.68} & \textbf{74.77} & \textbf{83.57}
      & \textbf{67.64} & \textbf{78.33} & \textbf{78.18}
      & \textbf{89.48} \\
    \midrule
    \rowcolor{tablegray}
    \multicolumn{10}{c}{\textit{Retain 10\% Visual Tokens ($\downarrow 90\%$)}}
      & \multicolumn{9}{c}{\textit{Retain 10\% Visual Tokens ($\downarrow 90\%$)}} \\
    DART & 7.11 & 7.65 & 8.11 & 6.31 & 7.00
      & 7.04 & 7.99 & 7.20 & 8.49
      & 10.58 & 9.69 & 10.93 & 8.54 & 7.63 & 9.06
      & 9.29 & 9.88 & 10.81 \\
    N{\"u}wa & 36.33 & 37.81 & 33.41 & 29.16 & 31.02
      & 26.51 & 31.76 & 32.58 & 37.44
      & 41.57 & 52.27 & 33.41 & 36.49 & 45.41 & 28.53
      & 38.97 & 37.87 & 44.60 \\
    ApET & 12.37 & 12.14 & 12.33 & 11.08 & 11.33
      & 10.55 & 12.05 & 11.75 & 13.59
      & 19.00 & 18.30 & 19.51 & 15.90 & 15.93 & 16.94
      & 19.30 & 19.50 & 20.63 \\
    ZOO-Prune & 29.72 & 33.11 & 23.98 & 26.32
      & 30.34 & 20.84 & 26.96 & 26.74 & 31.52
      & 26.13 & 28.94 & 24.75 & 22.99 & 25.27 & 21.01
      & 25.25 & 25.27 & 28.43 \\
    VScan & 25.00 & 27.84 & 23.32 & 20.87 & 23.79
      & 18.49 & 22.39 & 22.43 & 26.65
      & 20.75 & 21.67 & 18.65 & 17.90 & 17.52 & 15.63
      & 19.81 & 18.62 & 21.45 \\
    SpecFlow & 23.36 & 27.22 & 20.10 & 20.72
      & 23.98 & 16.20 & 18.16 & 19.79 & 24.50
      & 14.21 & 14.87 & 11.56 & 12.25 & 12.28 & 10.04
      & 12.48 & 12.20 & 14.21 \\
    \textbf{\method{}} & \textbf{62.72} & \textbf{67.37}
      & \textbf{56.76} & \textbf{55.81} & \textbf{60.09}
      & \textbf{47.02} & \textbf{54.53} & \textbf{54.01}
      & \textbf{66.38} & \textbf{59.18} & \textbf{66.43}
      & \textbf{55.60} & \textbf{51.17} & \textbf{60.04}
      & \textbf{46.27} & \textbf{54.17} & \textbf{55.12}
      & \textbf{63.74} \\
    \bottomrule
  \end{tabular*}
  \caption{Referring expression grounding comparison on Qwen2.5-VL-7B and
  InternVL2.5-8B at two visual token budgets.}
  \label{tab:grounding-main}
\end{table*}

\subsection{Main Results}
\label{sec:exp-main-results}

\subsubsection{General Visual Understanding}

\paragraph{LLaVA-NeXT-7B.}
Table~\ref{tab:llava-next-main} compares \method{} with other methods at
three visual token budgets. \method{} achieves the highest average retention
at all three budgets, preserving 98.64\%, 97.79\%, and 95.35\% of the
unpruned model's average performance at 640, 320, and 160 tokens,
respectively. Compared with the strongest baseline at each budget, its
margins are 0.34, 1.44, and 1.47 percentage points, respectively. It retains
more than 95\% of the original performance even after removing 94.4\% of the
visual tokens.

\paragraph{Qwen2.5-VL-7B and InternVL2.5-8B.}
Table~\ref{tab:vqa-main} extends the evaluation to two additional backbones.
When retaining 25\% of the visual tokens, \method{} preserves 96.90\% and
98.20\% of the unpruned models' average performance on Qwen2.5-VL-7B and
InternVL2.5-8B, respectively. Even with only 10\% retained, it preserves
91.61\% and 94.82\%, surpassing all other methods in all four settings. At this tighter budget, \method{} also achieves
the highest raw score on three of the nine Qwen benchmarks and four of the
six InternVL metrics, demonstrating consistent performance across
architectures and visual understanding tasks.

\pagebreak[4]
\subsubsection{Referring Expression Grounding}
\paragraph{Qwen2.5-VL-7B and InternVL2.5-8B.}
Beyond maintaining strong performance on general visual understanding
benchmarks, \method{} delivers substantial gains in referring expression
grounding. Table~\ref{tab:grounding-main} shows that, for both backbones and
pruning ratios, \method{} achieves the highest mean retention among tested
reducers over the eight grounding splits. At a 75\% pruning ratio, its average retention reaches
88.53\% on Qwen2.5-VL-7B and 89.48\% on InternVL2.5-8B, exceeding the best
averages among the other methods by 3.66 and 14.99 percentage points,
respectively. These results demonstrate the effectiveness of \method{} in
mitigating grounding degradation under visual token reduction. Even at a
90\% pruning ratio, it retains 66.38\% on Qwen2.5-VL-7B and 63.74\% on
InternVL2.5-8B. These retention rates exceed the best averages among the
other methods by 28.94 and 19.14 percentage points, respectively.

\subsection{Ablation Study}
\label{sec:exp-ablation}

We evaluate the two main components of \method{} on Qwen2.5-VL-7B while
retaining 25\% of the visual tokens. \textit{Global relevance} selects the
$N_R$ tokens with the highest text relevance scores, whereas
\textit{Coverage-preserving} combines spatial representative selection with
discarded feature aggregation. \textit{None} and \textit{Full} denote
whether the normalized attention correction is disabled or enabled. All
variants use the same token budget and evaluation protocol.

\begin{table}[!tb]
  \centering
  \footnotesize
  \setlength{\tabcolsep}{3pt}
  \begin{tabular*}{\columnwidth}{@{\extracolsep{\fill}}llcc@{}}
    \toprule
    Token reduction & Correction & Ground. (\%) & Gen. Avg. (\%) \\
    \midrule
    Global relevance & None & 47.84 & 91.18 \\
    Global relevance & Full & 48.92 & 92.88 \\
    Coverage-preserving & None & 78.33 & 91.56 \\
    \textbf{Coverage-preserving} & \textbf{Full}
      & \textbf{88.53} & \textbf{96.90} \\
    \bottomrule
  \end{tabular*}
  \caption{Ablation of the two main components of \method{} on
  Qwen2.5-VL-7B at a 25\% visual token budget.}
  \label{tab:component-ablation}
\end{table}

Replacing global relevance with coverage-preserving reduction provides the
largest grounding improvement: without correction, average retention rises
from 47.84\% to 78.33\%, while general visual-understanding retention changes
only from 91.18\% to
91.56\%.  This contrast is consistent with coverage-preserving reduction
primarily addressing the spatial information required for grounding.
Adding correction to global relevance yields smaller gains of 1.08 points
on grounding and 1.70 points on general visual understanding because it can
adjust retained tokens
but cannot recover regions without a retained representative for grounding.  When combined
with coverage-preserving reduction, correction provides larger gains of
10.20 points on grounding and 5.34 points on general visual understanding,
reaching 88.53\% and
96.90\%, respectively.  These results indicate that the two components are
complementary: coverage-preserving reduction retains spatially distributed
representatives, while correction adjusts attention over them.

\subsection{Efficiency Analysis}
\label{sec:exp-efficiency}

To evaluate the efficiency of \method{}, we compare analytic TFLOPs, peak GPU
memory, and end-to-end latency on Qwen2.5-VL-7B at a 75\% pruning ratio on
the POPE dataset. All experiments are conducted on a single NVIDIA RTX 4090.
General visual-understanding retention is reported separately using the
nine-benchmark averages from
Table~\ref{tab:vqa-main}.

\begin{table}[!tb]
  \centering
  \footnotesize
  \setlength{\tabcolsep}{2.5pt}
  \begin{tabular}{lcccc}
    \toprule
    Method & Gen. Ret. $\uparrow$ & TFLOPs $\downarrow$
      & Mem. $\downarrow$ & E2E $\downarrow$ \\
      & (\%) & & (GiB) & (ms) \\
    \midrule
    \rowcolor{tablegray}
    Vanilla & 100.00 & 6.75 & 15.72 & 148.90 \\
    DART & 93.06 & 3.18 & 15.61 & 94.04 \\
    N{\"u}wa & 96.14 & 3.22 & 16.32 & 158.36 \\
    ApET & 93.87 & \textbf{3.17} & 16.50 & \textbf{91.61} \\
    ZOO-Prune & 93.91 & 7.27 & 15.65 & 126.41 \\
    VScan & 95.59 & \textbf{3.17} & 16.70 & 112.75 \\
    SpecFlow & 90.05 & \textbf{3.17} & 15.62 & 100.20 \\
    \textbf{\method{} (ours)} & \textbf{96.90} & 3.22
      & \textbf{15.59} & 96.39 \\
    \bottomrule
  \end{tabular}
  \caption{Efficiency comparison on Qwen2.5-VL-7B at a 25\% visual token
  budget.}
  \label{tab:efficiency}
\end{table}

As shown in Table~\ref{tab:efficiency}, compared with the unpruned model, \method{} reduces analytic
FLOPs by 52.3\% and achieves a $1.54\times$ speedup. Its analytic TFLOPs and
latency are comparable to those of the most efficient competing methods,
while it records the lowest measured peak memory.

\section{Conclusion}
\label{sec:conclusion}

We introduced \method{}, a training-free framework that combines
coverage-preserving token reduction with a prior-weighted decoder-attention
correction. \method{} retains spatially distributed, text-relevant
representatives and aggregates discarded features into them. It improves
referring expression grounding on two VLM backbones while maintaining strong
visual understanding and captioning performance across three. At 75\% pruning on
Qwen2.5-VL-7B, it retains 88.53\% of grounding and 96.90\% of average visual
understanding performance, with 52.3\% fewer analytic FLOPs and a
$1.54\times$ speedup.

\clearpage
\setlength{\dbltextfloatsep}{\carveOriginalDblTextFloatSep}
\section*{Acknowledgments}
This work was supported by the Beijing Natural Science Foundation (JR25020), the National Natural Science Foundation of China under Grant No. 62293484, and the Tsinghua University Initiative Scientific Research Program.

\bibliography{aaai2027}

\clearpage
\appendix
\section*{Appendices}

These appendices provide the inference procedure
(Appendix~\ref{app:inference}), exact token-reduction details
(Appendix~\ref{app:implementation}), attention-correction implementation
(Appendix~\ref{app:correction}), runtime and backbone integration
(Appendix~\ref{app:runtime}), and evaluation protocols
(Appendix~\ref{app:evaluation}). Figures~\ref{fig:qualitative-montage}--%
\ref{fig:qualitative-montage-3} provide twelve qualitative examples.

\input{appendix}

\end{document}

%% file: appendix.tex
\section{End-to-End Inference Procedure}
\label{app:inference}

Algorithm~\ref{alg:carve-inference} summarizes how the components described
in the main paper are combined. The frozen first-layer projections are used
only to obtain the statistics needed for representative selection and attention
correction. The reduced state itself enters the native decoder stack.

\begin{algorithm}[H]
\caption{\method{} inference}
\label{alg:carve-inference}
\footnotesize
\begin{algorithmic}[1]
\REQUIRE Full multimodal state $H^F$; visual-token budget $N_R$; frozen VLM
\ENSURE Autoregressive response
\STATE Compute first-layer text-to-visual relevance scores $\{a_i\}$ from
$H^F$
\STATE Construct $N_R$ spatial cells and select one representative per cell
\STATE Aggregate the original visual token states into the retained
representatives to obtain the reduced visual tokens $V^R$ and state $H^R$
\STATE Use the same frozen first-layer Q/K projections to obtain attention
statistics from $H^F$ and $H^R$
\STATE Estimate the contrast decrease $B_h$, reduced-state prior
$\pi_{hk}$, and relative shift $U_{hk}$
\STATE Normalize these quantities into the per-key visual bias $\beta_{hk}$
\STATE Run the native decoder stack on $H^R$, adding $\beta_{hk}$ to the
corresponding visual-key logits in every layer
\STATE \textbf{return} the response produced by the native final
normalization and language-model head
\end{algorithmic}
\end{algorithm}

\section{Coverage-Preserving Token Reduction: Exact Details}
\label{app:implementation}

\paragraph{Reference point layout.}
Let $n_t$ be the number of visual tokens in grid $t$.
\method{} first sets $K_t=\lfloor N_Rn_t/N\rfloor$. When $N_R$ is at least
the number of nonempty grids, any zero allocation is raised to one.
Remaining points are then added or removed according to the fractional
allocation residual, with ties resolved by grid order, until
$\sum_tK_t=N_R$. When $N_R$ is at least the number of nonempty grids, points
are removed without reducing any nonempty-grid allocation below one.

For a group with an $H_t\times W_t$ token grid and budget $K_t$, \method{}
selects a row count $R_t$ from the values that can place all $K_t$ points
without assigning more than $W_t$ points to any row. Among these values, it
chooses the one that minimizes
\[
  \left|
    \log\frac{H_t/R_t}{W_tR_t/K_t}
  \right|.
\]
The rows are placed at evenly spaced vertical coordinates. Each row receives
either $\lfloor K_t/R_t\rfloor$ or $\lceil K_t/R_t\rceil$ points, with the
extra points assigned to the earliest rows. Within a row containing $C$
points, their horizontal indices are
\[
  \left\lfloor
    \frac{(j+\varphi_r)W_t}{C}
  \right\rfloor,
  \qquad
  j=0,\ldots,C-1,
\]
where $\varphi_r=0.25$ for even rows and $\varphi_r=0.75$ for odd rows.
Each constructed point is matched to the nearest visual token in its grid. If
multiple points select the same token, they are processed in row order and
each repeated match is replaced by the nearest unused token.
Let $i_c^0$ denote the reference token matched to point $c$. Each visual token
is assigned to its nearest reference:
\[
  c(i)=\arg\min_{1\leq c\leq N_R}
  \left\|\mathbf p_i-\mathbf p_{i_c^0}\right\|_2,
  \qquad
  \mathcal C_c=\{i\mid c(i)=c\}.
\]
Distance ties are resolved by reference order.

\paragraph{Reliability factors for representative selection.}
We use the text-to-visual relevance scores $a_i$ defined in the main paper to
compute the global reliability $\kappa$ and the cell reliability
$\zeta_c$. To obtain the within-cell relevance $u_i$, we first apply one
smoothing step on each temporal slice of the visual grid. Let
$\mathcal N(i)$ contain the horizontally and vertically adjacent occupied
tokens of $i$ in the same slice, let $d_i=|\mathcal N(i)|$, and let
$d_{\max}=\max_i d_i$. The smoothed score is
\[
  \widetilde a_i
  =
  a_i+
  \frac{\sum_{j\in\mathcal N(i)}a_j-d_i a_i}
       {d_{\max}+1}.
\]
We then normalize these scores within each cell:
\[
  u_i=
  \frac{\widetilde a_i-\min_{j\in\mathcal C_c}\widetilde a_j}
       {\max\!\left(
          \max_{j\in\mathcal C_c}\widetilde a_j
          -\min_{j\in\mathcal C_c}\widetilde a_j,
          10^{-12}\right)},
  \qquad i\in\mathcal C_c.
\]
This update preserves the sum of the relevance scores because the
four-neighbor grid graph is undirected. For cell $\mathcal C_c$, the
normalized spatial distance used in the selection score is
\[
  \delta_i=
  \operatorname{clip}_{[0,1]}
  \left(
    \frac{\|\mathbf p_i-\mathbf p_{i_c^0}\|_2}
         {\min_{c'\neq c}
          \|\mathbf p_i-\mathbf p_{i_{c'}^0}\|_2}
  \right).
\]
We then define
\[
  \nu_i=\frac{a_i}{\sum_{j=1}^{N}a_j},
  \qquad
  P_a=\max_i\nu_i.
\]
Let $\mathcal Q$ be the set of post-visual text positions used in the main
paper and let $M_q=|\mathcal Q|$. For each $m\in\mathcal Q$, let
$\mathbf x_m$ be its input state in $H^F$. We set
$n_m=\max(\|\mathbf x_m\|_2,10^{-8})$ and define
\[
  w_m=\frac{n_m}{\sum_{m'\in\mathcal Q}n_{m'}},
  \qquad
  E_T=-\frac{\sum_{m\in\mathcal Q}w_m\log w_m}{\log M_q}.
\]
We set $E_T=0$ when $M_q\leq 1$. The joint concentration is
$J=P_a(1-E_T)$. With $\tau_0=0.00144$ and $\tau_1=0.00260$, the global
reliability is
\[
  \begin{aligned}
    \kappa
    &=
    \operatorname{clip}_{[0,1]}
    \left(\frac{J-\tau_0}{\tau_1-\tau_0}\right),\\
    \operatorname{clip}_{[0,1]}(x)
    &=\min(1,\max(0,x)).
  \end{aligned}
\]

The global factor $\gamma$ is computed from the normalized entropy of the
text-to-visual relevance distribution:
\[
  \begin{aligned}
    E_V&=-\frac{\sum_{i=1}^{N}\nu_i\log\nu_i}{\log N},\\
    \gamma
    &=\operatorname{clip}_{[0,1]}
    \left(\frac{0.92-E_V}{0.92-0.82}\right).
  \end{aligned}
\]
For cell $\mathcal C_c$, let
$a_c^{\max}=\max_{i\in\mathcal C_c}a_i$ and
$\bar a_c=|\mathcal C_c|^{-1}\sum_{i\in\mathcal C_c}a_i$. Its normalized
relevance contrast is
\[
  \chi_c=
  \operatorname{clip}_{[0,1]}
  \left(
    \frac{a_c^{\max}-\bar a_c}
         {\max(a_c^{\max},10^{-12})}
  \right),
  \qquad
  \zeta_c=\gamma\chi_c.
\]
Thus, $\kappa$ controls the global strength of representative displacement,
whereas $\zeta_c$ controls how strongly the normalized relevance $u_i$
influences selection within cell $c$.

\paragraph{Discarded feature aggregation details.}
For $m\in\mathcal Q$, let $\widehat{\mathbf x}_m$ be the normalized input
state at that position in $H^F$, and let
$\bar{\mathbf x}$ be the normalized mean of these states. We compute
\[
  \begin{aligned}
    d_T
    &=1-\frac{1}{M_q}\sum_{m\in\mathcal Q}
    \widehat{\mathbf x}_m^{\mathsf T}\bar{\mathbf x},\\
    \lambda
    &=\operatorname{clip}_{[0,1]}
    \left(\frac{d_T-0.670}{0.685-0.670}\right).
  \end{aligned}
\]
For source token $i$, let $n_1(i)$ and $n_2(i)$ be its two nearest retained
representatives in normalized coordinate space. Its projection onto the
segment between them and its feature compatibility with each representative
are
\[
  \begin{aligned}
    z_i &=
    \operatorname{clip}_{[0,1]}
    \frac{(\mathbf p_i-\mathbf p_{n_1(i)})^{\mathsf T}
    (\mathbf p_{n_2(i)}-\mathbf p_{n_1(i)})}
    {\|\mathbf p_{n_2(i)}-\mathbf p_{n_1(i)}\|_2^2},\\
    c_{ir} &= \frac{1+
    \widehat{\mathbf v}_i^{\mathsf T}
    \widehat{\mathbf v}_{n_r(i)}}{2},
    \qquad
    \eta_i=\min\left(1,\frac{2c_{i2}}{c_{i1}+c_{i2}}\right).
  \end{aligned}
\]
We set $\eta_i=1$ when its denominator is zero. The two nonzero assignment
weights are
\[
  \theta_i=\lambda z_i\eta_i,\qquad
  \omega_{i,n_1(i)}=1-\theta_i,\qquad
  \omega_{i,n_2(i)}=\theta_i.
\]
To compute spatial coherence $\xi$, we take the visual tokens with the
largest 10\% of the text-to-visual relevance scores $a_i$ and measure the fraction that
have at least one horizontally or vertically adjacent token in the same
set. Let $\bar f_i\in[0,1]$ be the min--max normalized value of
$\|\mathbf v_i^F\|_2$ over the visual sequence. The source contribution weight used in
the discarded feature-aggregation rule in the main paper is
\[
  q_i=\exp\!\left(5(1-\lambda\xi)\bar f_i\right).
\]
The aggregation in the main paper uses the representative anchor weight
$\alpha_{\mathrm{anc}}=4$.
The optional spatial distance decay is disabled in all reported
experiments.

\section{Normalized Attention Correction: Implementation Details}
\label{app:correction}

\paragraph{Reduced-state prior.}
The prior used to normalize the attention correction is the mean
reduced-state probability over the associated query heads and text-query
positions:
\[
  \pi_{hk}
  =
  \frac{1}{GM_q}
  \sum_{g=1}^{G}\sum_{m\in\mathcal Q}P^R_{hgmk}.
\]

\paragraph{Decoding-time bias injection.}
During autoregressive decoding, the same query-independent bias $\beta_{hj}$
is added to the retained visual-key logits in every decoder layer. This is the
same logit modification realized by the auxiliary-coordinate construction
during prefill. Nonvisual and newly generated keys receive zero bias, and the
KV cache retains the backbone's native head dimension.

\makeatletter
\setlength{\@fptop}{0pt}
\setlength{\@dblfptop}{0pt}
\makeatother

\begin{figure*}[!t]
  \centering
  \begin{minipage}{0.90\textwidth}
    \centering
    \input{Figures/carve_qualitative_montage}
  \end{minipage}
  \caption{Qualitative $2\times2$ component comparison on four RefCOCO
  examples. Dashed boxes mark referred regions, rings show retained visual
  support, and marker area visualizes key-wise attention.}
  \label{fig:qualitative-montage}
\end{figure*}
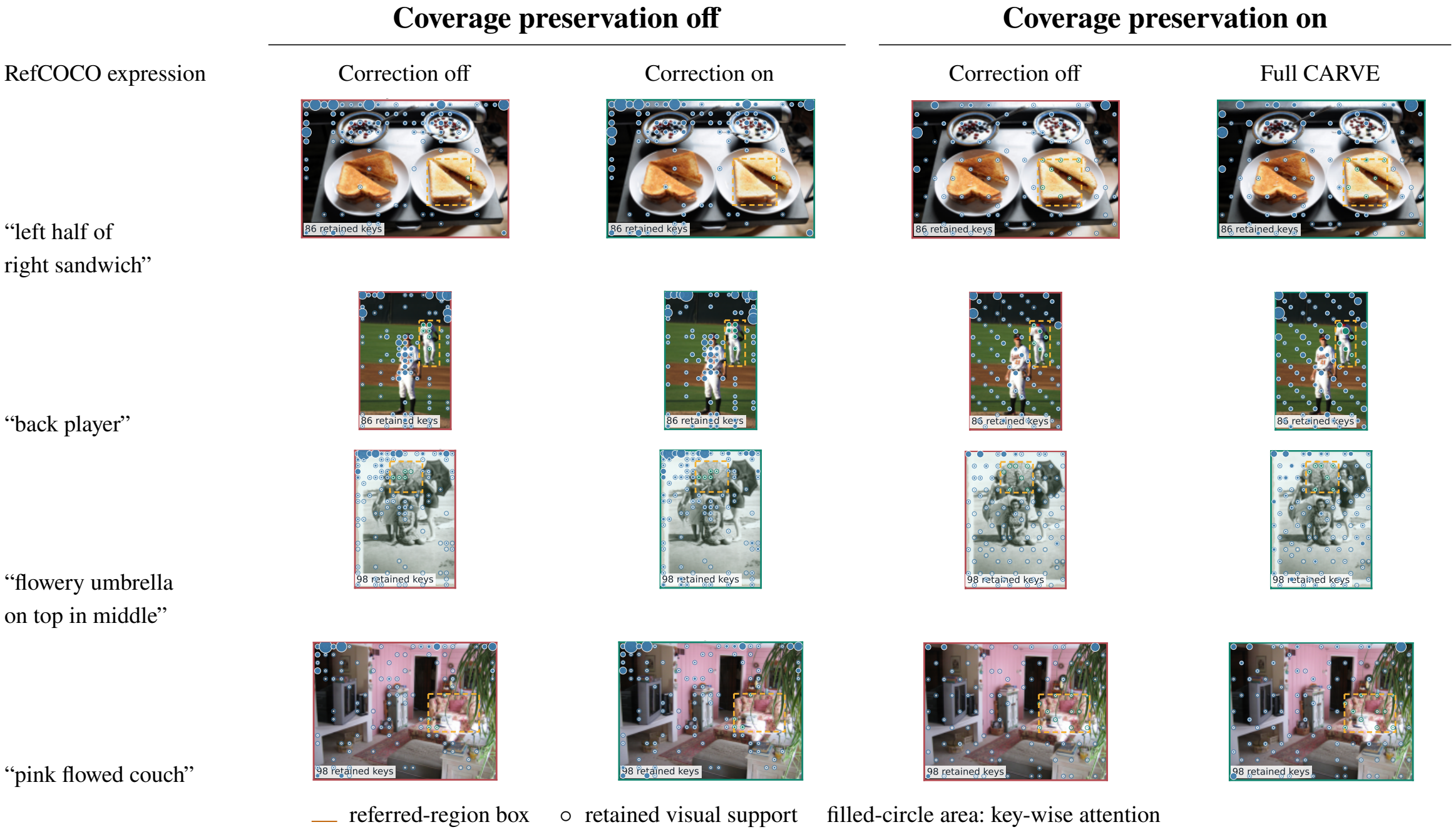

\begin{figure*}[p]
  \centering
  \begin{minipage}{0.90\textwidth}
    \centering
    \input{Figures/carve_qualitative_montage_2}
    \captionof{figure}{Additional qualitative $2\times2$ component
    comparisons on four challenging RefCOCO examples. Visualization
    conventions follow Figure~\ref{fig:qualitative-montage}.}
    \label{fig:qualitative-montage-2}
  \end{minipage}

  \vspace{0.4em}

  \begin{minipage}{0.90\textwidth}
    \centering
    \input{Figures/carve_qualitative_montage_3}
    \captionof{figure}{Additional qualitative $2\times2$ component
    comparisons across diverse RefCOCO scenes. Visualization conventions
    follow Figure~\ref{fig:qualitative-montage}.}
    \label{fig:qualitative-montage-3}
  \end{minipage}
\end{figure*}

\paragraph{Qualitative comparisons.}
Figures~\ref{fig:qualitative-montage}--\ref{fig:qualitative-montage-3}
visualize twelve RefCOCO examples using the same $2\times2$ component design
as the main ablation, with coverage preservation and attention correction
independently enabled or disabled. The comparisons distinguish whether the
referred region retains visual support from how attention is distributed over
the retained keys. Across diverse objects and scene layouts, the full
configuration combines regional support with attention rebalancing,
illustrating the complementary roles of the two components.

\section{Runtime Scope and Backbone Integration}
\label{app:runtime}

\paragraph{Computation and storage.}
Table~\ref{tab:runtime-scope} distinguishes one-time analysis quantities from
states retained during decoder execution. In particular, the full state is
used only for one-time token reduction and frozen analysis, whereas the
native decoder operates on the reduced state. The correction is therefore
represented by a compact per-key bias rather than a second full-state decoder
pass. The relevance scores, token reduction, shift statistics, and
$\beta_{hk}$ are computed once per input. During decoder execution, only the
compact per-key bias is reused by each self-attention layer, while the KV
cache retains its native width.

\begin{table}[H]
  \centering
  \small
  \setlength{\tabcolsep}{3pt}
  \renewcommand{\arraystretch}{1.08}
  \begin{tabular}{>{\raggedright\arraybackslash}p{0.17\columnwidth}
                  >{\raggedright\arraybackslash}p{0.25\columnwidth}
                  >{\raggedright\arraybackslash}p{0.18\columnwidth}
                  >{\raggedright\arraybackslash}p{0.22\columnwidth}}
    \toprule
    Quantity & Role & Frequency & Lifetime or storage \\
    \midrule
    $H^F$
      & Token reduction, full-state relevance, and attention statistics
      & Once per input
      & Released after reduction and shift estimation \\
    $a_i$
      & Representative selection
      & Once per input
      & Released after reduction \\
    $H^R$
      & Input to the native decoder stack
      & Once per input
      & Propagated by the decoder \\
    Correction statistics
      & Normalize $B_h$, $U_{hk}$, and $\pi_{hk}$
      & Once per input
      & Released after forming $\beta_{hk}$ \\
    $\beta_{hk}$
      & Bias on retained visual-key logits
      & Estimated once
      & Reused in all decoder layers \\
    KV cache
      & Autoregressive keys and values
      & Updated during decoding
      & Native head dimension only \\
    \bottomrule
  \end{tabular}
  \caption{Runtime scope of the principal \method{} quantities.}
  \label{tab:runtime-scope}
\end{table}

\paragraph{Backbone integration interface.}
\method{} uses the visual-token interval and native spatial coordinates
provided by each backbone's preprocessing pipeline. It preserves the order
and values of all nonvisual tokens and replaces only $V^F$ with $V^R$ in the
multimodal sequence. Full- and reduced-state statistics are computed with the
same input normalization, Q/K projections, and positional transformation as
the backbone's first decoder layer. Apart from adding $\beta_{hk}$ to the
visual-key logits, the native decoder blocks, final normalization,
language-model head, and generation procedure are unchanged.
Consequently, adapting \method{} to a backbone requires only identifying its
visual-token layout and exposing these native first-layer operations.

\begin{table}[H]
  \centering
  \small
  \setlength{\tabcolsep}{4pt}
  \renewcommand{\arraystretch}{1.08}
  \begin{tabular}{>{\raggedright\arraybackslash}p{0.25\columnwidth}
                  >{\raggedright\arraybackslash}p{0.20\columnwidth}
                  >{\raggedright\arraybackslash}p{0.43\columnwidth}}
    \toprule
    Backbone & Reported budgets & Backbone-specific adapter input \\
    \midrule
    Qwen2.5-VL-7B
      & 25\%, 10\%
      & Visual-token span and native grid coordinates \\
    LLaVA-NeXT-7B
      & 640, 320, 160
      & Visual-token span and native grid coordinates \\
    InternVL2.5-8B
      & 25\%, 10\%
      & Visual-token span and native grid coordinates \\
    \bottomrule
  \end{tabular}
  \caption{Backbone-specific information required by the \method{} adapter.
  The native preprocessing, decoder blocks, and generation path are
  otherwise retained.}
  \label{tab:backbone-interface}
\end{table}

\section{Experimental Protocol and Reproducibility}
\label{app:evaluation}

\paragraph{Models and token budgets.}
We evaluate Qwen2.5-VL-7B, LLaVA-NeXT-7B, and InternVL2.5-8B without updating
their pretrained parameters. For Qwen2.5-VL-7B and InternVL2.5-8B, the two
reported operating points retain 25\% and 10\% of the visual tokens. For
LLaVA-NeXT-7B, the reported budgets retain 640, 320, and 160 visual tokens.
The representative count $N_R$ equals the target visual-token budget.

\paragraph{Fixed settings.}
Table~\ref{tab:fixed-settings} consolidates the design choices held constant
throughout the reported experiments. 

\begin{table}[H]
  \centering
  \small
  \setlength{\tabcolsep}{3pt}
  \renewcommand{\arraystretch}{1.10}
  \begin{tabular}{>{\raggedright\arraybackslash}p{0.29\columnwidth}
                  >{\raggedright\arraybackslash}p{0.32\columnwidth}
                  >{\raggedright\arraybackslash}p{0.29\columnwidth}}
    \toprule
    Setting & Fixed value & Role \\
    \midrule
    Aggregation recipients per source token
      & 2
      & Two-nearest-representative aggregation \\
    Representative anchor weight $\alpha_{\mathrm{anc}}$
      & 4
      & Preserve the selected representative \\
    Reliability interval $(\tau_0,\tau_1)$
      & $(0.00144, 0.00260)$
      & Global reliability $\kappa$ \\
    Entropy endpoints
      & $(0.92, 0.82)$
      & Text-to-visual relevance concentration $\gamma$ \\
    Dispersion endpoints
      & $(0.670, 0.685)$
      & Text-state diversity factor $\lambda$ \\
    Relevance subset
      & Top 10\%
      & Spatial-coherence estimate \\
    Source-contribution exponent scale
      & 5
      & Feature-magnitude weighting \\
    Spatial distance decay
      & Disabled
      & Optional aggregation factor \\
    \bottomrule
  \end{tabular}
  \caption{Settings fixed across all reported experiments.}
  \label{tab:fixed-settings}
\end{table}

\paragraph{Backbone-specific inference.}
We retain each backbone's native image preprocessing, prompt construction,
and positional convention. LLaVA-NeXT-7B is evaluated with the official
LLaVA model loader and the \texttt{vicuna\_v1} conversation template.
Qwen2.5-VL-7B uses the official Hugging Face implementation and
\texttt{qwen-vl-utils}. Its official evaluation configuration used here sets
\texttt{min\_pixels=200704} and \texttt{max\_pixels=1605632}.
InternVL2.5-8B uses its official evaluation prompts, image preprocessing, and
dynamic tiling. All reported outputs are regenerated with greedy decoding.
CARVE computes selection and correction statistics separately for every
input and performs no task-specific training or parameter update.

\paragraph{Baseline alignment.}
For each backbone, the dense model, CARVE, and locally reproduced baselines
share the same checkpoint, image preprocessing, prompt template, dataset
manifest, decoding rule, and scorer. Local ports modify only the
token-reduction mechanism needed to run a baseline on the corresponding
backbone. The \textsc{Vanilla} row is therefore a protocol-matched dense
reference and supplies the denominator for retention averages.

\paragraph{General visual-understanding scoring.}
We use official scorers whenever available. GQA uses normalized exact-match
accuracy on the balanced test-dev split. MMBench and MMBench-CN use strict
circular accuracy. MME reports its official aggregate perception and
cognition score. POPE reports mean F1 over its random, popular, and
adversarial subsets after restoring the official question order. ScienceQA
uses image-subset accuracy. TextVQA and VizWiz use the standard VQA answer
normalization and consensus rule, with VizWiz evaluated on its 8,000-example
test split. VQAv2 is submitted to EvalAI for test-dev accuracy, and
OK-VQA uses the official VQA consensus accuracy. NoCaps reports raw CIDEr.

\paragraph{Referring-expression grounding scoring.}
We report the eight standard splits: RefCOCO val/testA/testB, RefCOCO+
val/testA/testB, and RefCOCOg val/test. A predicted box is parsed from the
generated response and mapped to the original image coordinates. It is
counted as correct when its intersection over union with the ground-truth box
is at least $0.5$; an unparseable prediction is counted as incorrect. Each
table entry is the percentage of correct examples in that split.

\paragraph{Average retention and numerical precision.}
Let $s_{m,b}$ be the unrounded score of method $m$ on benchmark or split $b$.
Every reported average is
\begin{equation}
  \operatorname{Avg}(m)
  =\frac{100}{|\mathcal B|}
   \sum_{b\in\mathcal B}
   \frac{s_{m,b}}{s_{\textsc{Vanilla},b}} .
  \label{eq:average-retention}
\end{equation}
For LLaVA-NeXT-7B and Qwen2.5-VL-7B, $\mathcal B$ contains the nine
general visual-understanding benchmarks in the corresponding table. For
InternVL2.5-8B it contains the six displayed benchmarks, and for grounding it
contains the eight displayed split scores. Equation~\ref{eq:average-retention}
is evaluated before any table rounding; displayed precision does not affect
the average.

\paragraph{Efficiency protocol.}
Analytic TFLOPs, peak GPU memory, and end-to-end latency are measured on
Qwen2.5-VL-7B at the 25\% visual-token budget. Peak memory and wall-clock
latency are profiled with batch size one over the POPE dataset on a single
NVIDIA RTX 4090, using the same inference loop for every method. The
performance-retention column is computed separately from the nine-benchmark
general visual-understanding evaluation through
Equation~\ref{eq:average-retention}.

\paragraph{Software and repeated runs.}
Experiments use PyTorch 2.1.2 and Transformers 4.51.3. CARVE has no stochastic
training stage and uses greedy decoding, so each score comes from one complete
dataset evaluation.

%% file: Figures/carve_qualitative_montage.tex
\begingroup
\setlength{\tabcolsep}{1.5pt}
\renewcommand{\arraystretch}{1.02}
\centering
\begin{tabular}{@{}p{0.16\textwidth}cccc@{}}
  &
  \multicolumn{2}{c}{\footnotesize\textbf{Coverage preservation off}} &
  \multicolumn{2}{c}{\footnotesize\textbf{Coverage preservation on}} \\
  \cmidrule(lr){2-3}\cmidrule(lr){4-5}
  \scriptsize RefCOCO expression &
  \scriptsize Correction off &
  \scriptsize Correction on &
  \scriptsize Correction off &
  \scriptsize Full CARVE \\
  \addlinespace[2pt]
  \raggedright\scriptsize
  ``left half of\\right sandwich'' &
  \includegraphics[viewport=87.60 185.60 301.92 287.52,clip,width=0.195\textwidth]{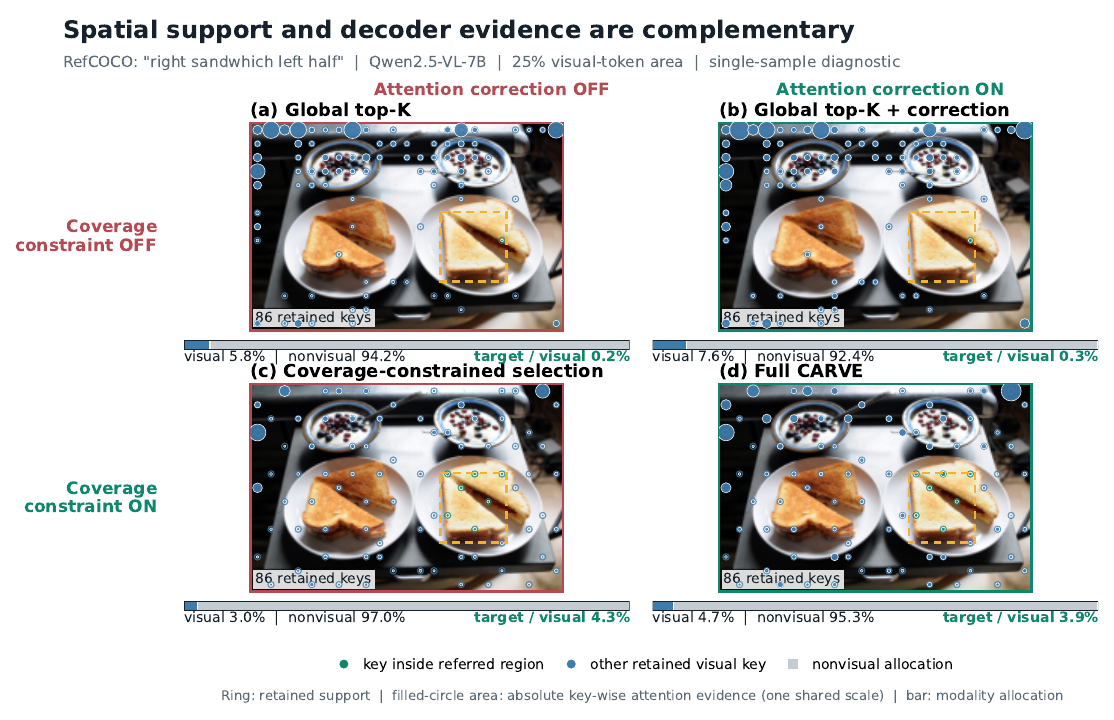} &
  \includegraphics[viewport=312.48 185.60 526.32 287.52,clip,width=0.195\textwidth]{Figures/diagnostic_candidate_row131.pdf} &
  \includegraphics[viewport=87.60 60.60 301.92 161.52,clip,width=0.195\textwidth]{Figures/diagnostic_candidate_row131.pdf} &
  \includegraphics[viewport=312.48 60.60 526.32 161.52,clip,width=0.195\textwidth]{Figures/diagnostic_candidate_row131.pdf} \\
  \addlinespace[2pt]
  \raggedright\scriptsize
  ``back player'' &
  \includegraphics[viewport=87.60 185.60 301.92 287.52,clip,width=0.195\textwidth]{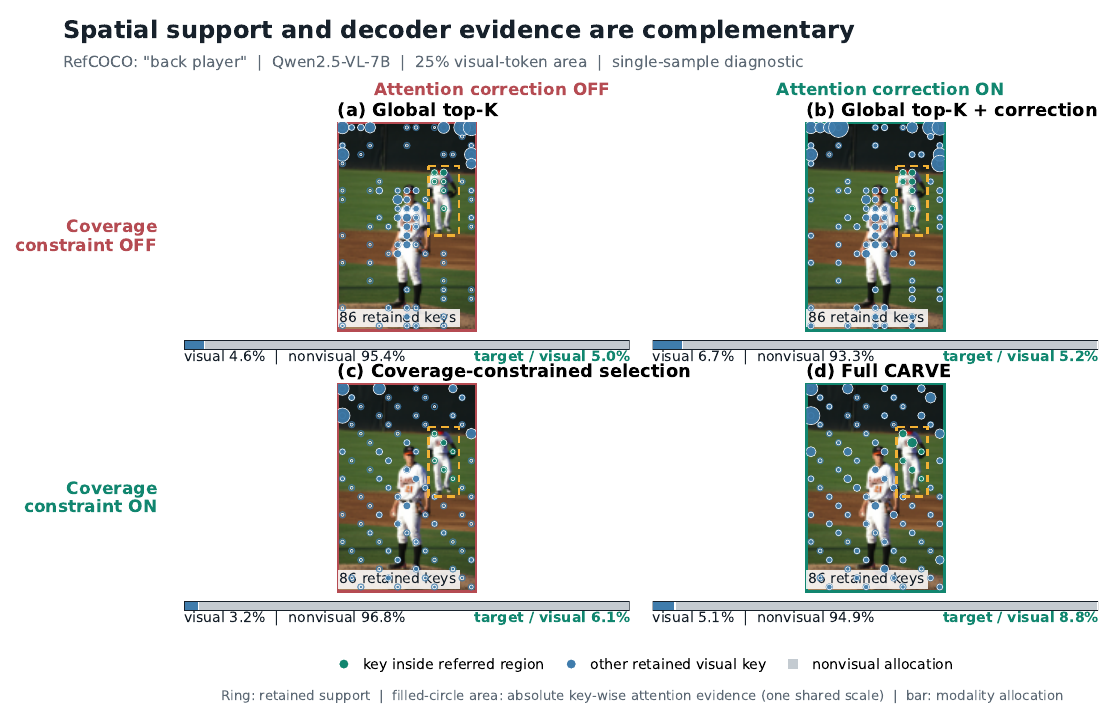} &
  \includegraphics[viewport=312.48 185.60 526.32 287.52,clip,width=0.195\textwidth]{Figures/diagnostic_candidate_row196.pdf} &
  \includegraphics[viewport=87.60 60.60 301.92 161.52,clip,width=0.195\textwidth]{Figures/diagnostic_candidate_row196.pdf} &
  \includegraphics[viewport=312.48 60.60 526.32 161.52,clip,width=0.195\textwidth]{Figures/diagnostic_candidate_row196.pdf} \\
  \addlinespace[2pt]
  \raggedright\scriptsize
  ``flowery umbrella\\on top in middle'' &
  \includegraphics[viewport=87.60 185.60 301.92 287.52,clip,width=0.195\textwidth]{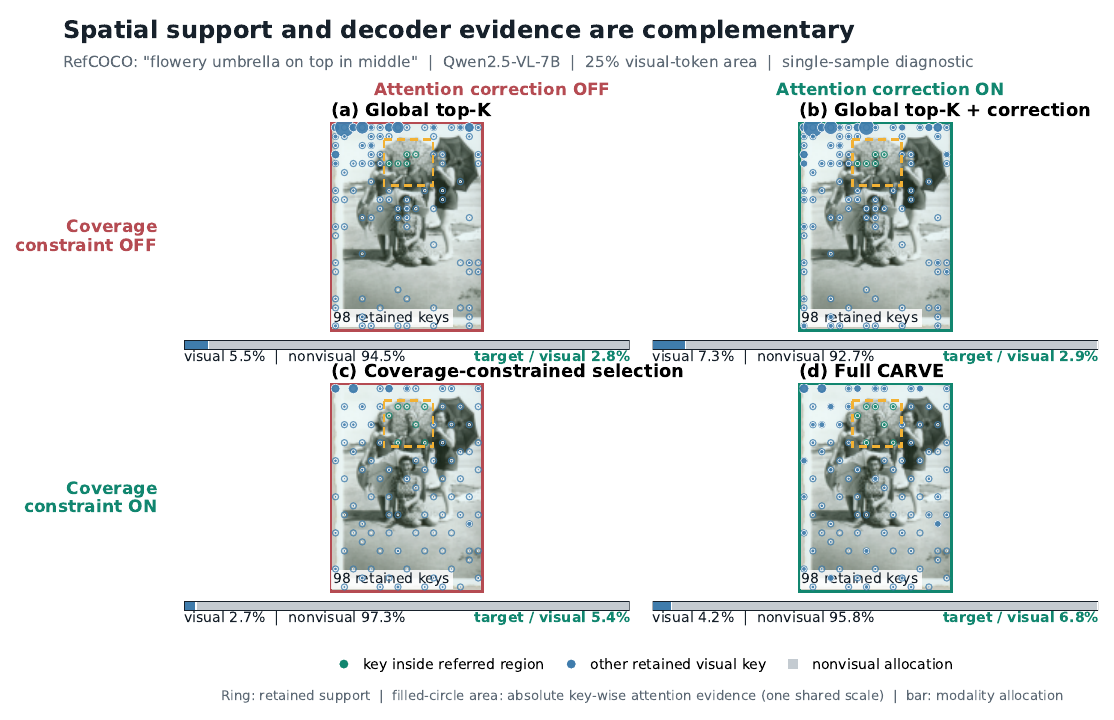} &
  \includegraphics[viewport=312.48 185.60 526.32 287.52,clip,width=0.195\textwidth]{Figures/diagnostic_candidate_row350.pdf} &
  \includegraphics[viewport=87.60 60.60 301.92 161.52,clip,width=0.195\textwidth]{Figures/diagnostic_candidate_row350.pdf} &
  \includegraphics[viewport=312.48 60.60 526.32 161.52,clip,width=0.195\textwidth]{Figures/diagnostic_candidate_row350.pdf} \\
  \addlinespace[2pt]
  \raggedright\scriptsize
  ``pink flowed couch'' &
  \includegraphics[viewport=87.60 185.60 301.92 287.52,clip,width=0.195\textwidth]{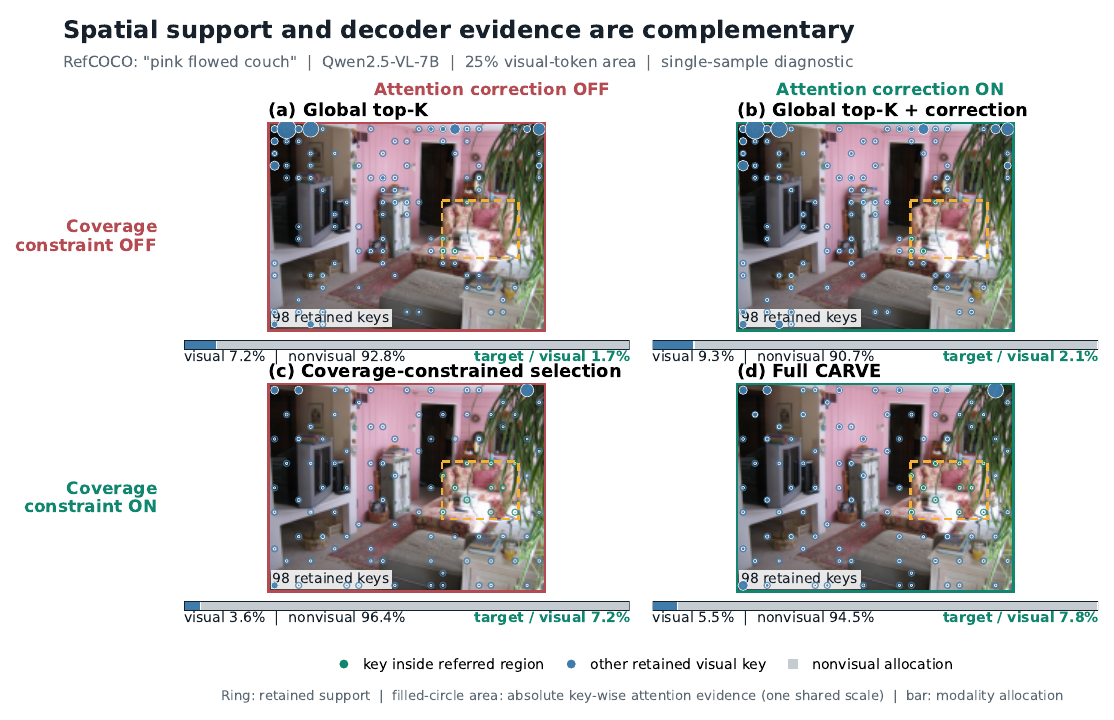} &
  \includegraphics[viewport=312.48 185.60 526.32 287.52,clip,width=0.195\textwidth]{Figures/diagnostic_candidate_row467.pdf} &
  \includegraphics[viewport=87.60 60.60 301.92 161.52,clip,width=0.195\textwidth]{Figures/diagnostic_candidate_row467.pdf} &
  \includegraphics[viewport=312.48 60.60 526.32 161.52,clip,width=0.195\textwidth]{Figures/diagnostic_candidate_row467.pdf} \\
\end{tabular}
\par\smallskip
\scriptsize
\textcolor{orange!75!black}{\rule{1.1em}{0.35pt}}\;
referred-region box
\quad
$\circ$\; retained visual support
\quad
filled-circle area: key-wise attention
\par
\endgroup

%% file: Figures/carve_qualitative_montage_2.tex
\begingroup
\setlength{\tabcolsep}{1.5pt}
\renewcommand{\arraystretch}{1.02}
\newcommand{\carvequalpanel}[2]{%
  \begin{minipage}[c]{0.195\textwidth}
    \centering
    \includegraphics[viewport=#1,clip,width=\linewidth]{#2}
  \end{minipage}%
}
\centering
\begin{tabular}{@{}p{0.16\textwidth}cccc@{}}
  &
  \multicolumn{2}{c}{\footnotesize\textbf{Coverage preservation off}} &
  \multicolumn{2}{c}{\footnotesize\textbf{Coverage preservation on}} \\
  \cmidrule(lr){2-3}\cmidrule(lr){4-5}
  \scriptsize RefCOCO expression &
  \scriptsize Correction off &
  \scriptsize Correction on &
  \scriptsize Correction off &
  \scriptsize Full CARVE \\
  \addlinespace[2pt]
  \raggedright\scriptsize
  ``the bottom head'' &
  \carvequalpanel{27 102.5 131 173}{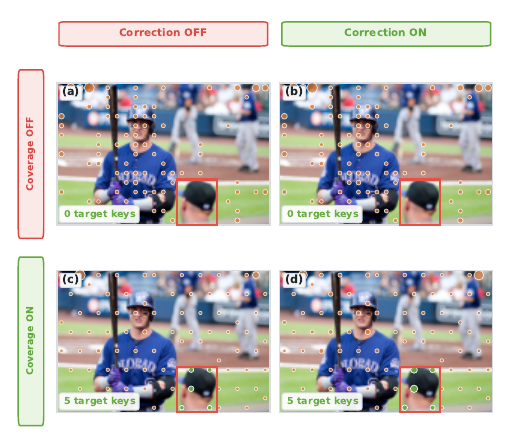} &
  \carvequalpanel{134 102.5 238 173}{Figures/diagnostic_candidate_row4267.pdf} &
  \carvequalpanel{27 13 131 83.5}{Figures/diagnostic_candidate_row4267.pdf} &
  \carvequalpanel{134 13 238 83.5}{Figures/diagnostic_candidate_row4267.pdf} \\
  \addlinespace[2pt]
  \raggedright\scriptsize
  ``front left chair'' &
  \carvequalpanel{27 102.5 131 173}{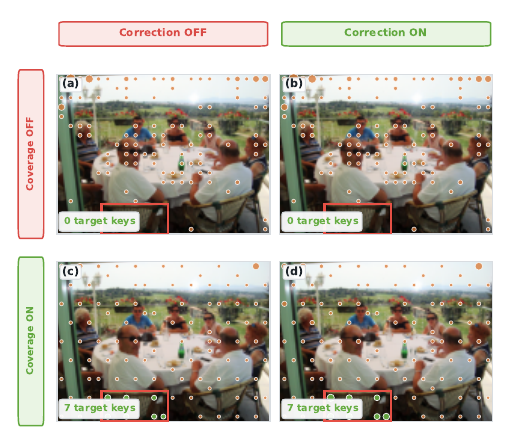} &
  \carvequalpanel{134 102.5 238 173}{Figures/diagnostic_candidate_row604.pdf} &
  \carvequalpanel{27 13 131 83.5}{Figures/diagnostic_candidate_row604.pdf} &
  \carvequalpanel{134 13 238 83.5}{Figures/diagnostic_candidate_row604.pdf} \\
  \addlinespace[2pt]
  \raggedright\scriptsize
  ``red freight car'' &
  \carvequalpanel{27 102.5 131 173}{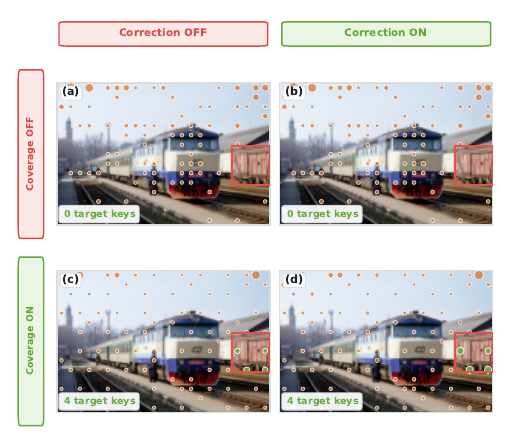} &
  \carvequalpanel{134 102.5 238 173}{Figures/diagnostic_candidate_row3715.pdf} &
  \carvequalpanel{27 13 131 83.5}{Figures/diagnostic_candidate_row3715.pdf} &
  \carvequalpanel{134 13 238 83.5}{Figures/diagnostic_candidate_row3715.pdf} \\
  \addlinespace[2pt]
  \raggedright\scriptsize
  ``rightmost broccoli piece'' &
  \carvequalpanel{27 102.5 131 173}{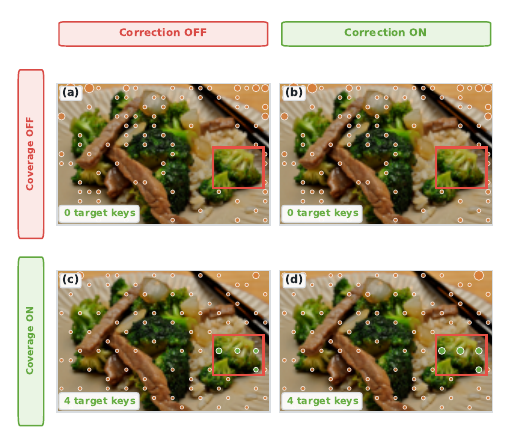} &
  \carvequalpanel{134 102.5 238 173}{Figures/diagnostic_candidate_row1239.pdf} &
  \carvequalpanel{27 13 131 83.5}{Figures/diagnostic_candidate_row1239.pdf} &
  \carvequalpanel{134 13 238 83.5}{Figures/diagnostic_candidate_row1239.pdf} \\
\end{tabular}
\par\smallskip
\scriptsize
\textcolor{orange!75!black}{\rule{1.1em}{0.35pt}}\;
referred-region box
\quad
$\circ$\; retained visual support
\quad
filled-circle area: key-wise attention
\par
\endgroup

%% file: Figures/carve_qualitative_montage_3.tex
\begingroup
\setlength{\tabcolsep}{1.5pt}
\renewcommand{\arraystretch}{1.02}
\newcommand{\carvequalpanel}[2]{%
  \begin{minipage}[c]{0.195\textwidth}
    \centering
    \includegraphics[viewport=#1,clip,width=\linewidth]{#2}
  \end{minipage}%
}
\centering
\begin{tabular}{@{}p{0.16\textwidth}cccc@{}}
  &
  \multicolumn{2}{c}{\footnotesize\textbf{Coverage preservation off}} &
  \multicolumn{2}{c}{\footnotesize\textbf{Coverage preservation on}} \\
  \cmidrule(lr){2-3}\cmidrule(lr){4-5}
  \scriptsize RefCOCO expression &
  \scriptsize Correction off &
  \scriptsize Correction on &
  \scriptsize Correction off &
  \scriptsize Full CARVE \\
  \addlinespace[2pt]
  \raggedright\scriptsize
  ``glass on left'' &
  \carvequalpanel{27 102.5 131 173}{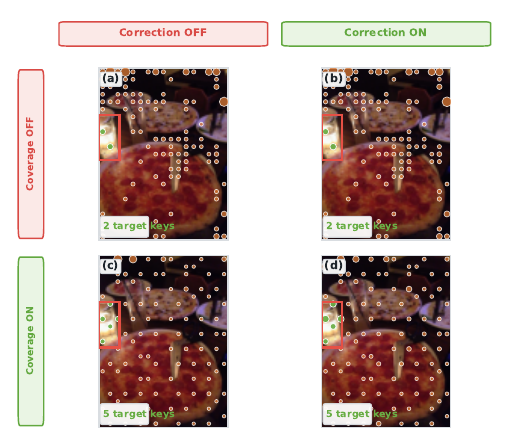} &
  \carvequalpanel{134 102.5 238 173}{Figures/diagnostic_candidate_row973.pdf} &
  \carvequalpanel{27 13 131 83.5}{Figures/diagnostic_candidate_row973.pdf} &
  \carvequalpanel{134 13 238 83.5}{Figures/diagnostic_candidate_row973.pdf} \\
  \addlinespace[2pt]
  \raggedright\scriptsize
  ``left cow butt'' &
  \carvequalpanel{27 102.5 131 173}{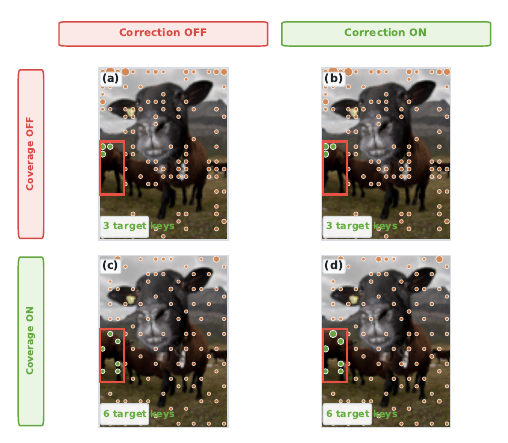} &
  \carvequalpanel{134 102.5 238 173}{Figures/diagnostic_candidate_row3385.pdf} &
  \carvequalpanel{27 13 131 83.5}{Figures/diagnostic_candidate_row3385.pdf} &
  \carvequalpanel{134 13 238 83.5}{Figures/diagnostic_candidate_row3385.pdf} \\
  \addlinespace[2pt]
  \raggedright\scriptsize
  ``back lady in blue'' &
  \carvequalpanel{27 102.5 131 173}{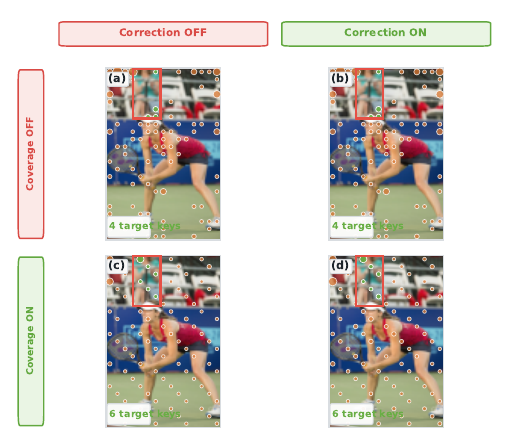} &
  \carvequalpanel{134 102.5 238 173}{Figures/diagnostic_candidate_row541.pdf} &
  \carvequalpanel{27 13 131 83.5}{Figures/diagnostic_candidate_row541.pdf} &
  \carvequalpanel{134 13 238 83.5}{Figures/diagnostic_candidate_row541.pdf} \\
  \addlinespace[2pt]
  \raggedright\scriptsize
  ``bus going left to right'' &
  \carvequalpanel{27 102.5 131 173}{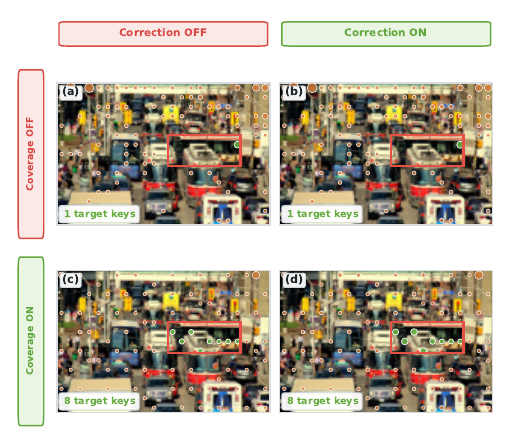} &
  \carvequalpanel{134 102.5 238 173}{Figures/diagnostic_candidate_row2077.pdf} &
  \carvequalpanel{27 13 131 83.5}{Figures/diagnostic_candidate_row2077.pdf} &
  \carvequalpanel{134 13 238 83.5}{Figures/diagnostic_candidate_row2077.pdf} \\
\end{tabular}
\par\smallskip
\scriptsize
\textcolor{orange!75!black}{\rule{1.1em}{0.35pt}}\;
referred-region box
\quad
$\circ$\; retained visual support
\quad
filled-circle area: key-wise attention
\par
\endgroup